\documentclass[journal,twoside]{IEEEtran}
\usepackage{cite}
\usepackage{amsthm} % 定理、命题、推论等环境
\newtheorem{proposition}{Proposition}
\newtheorem{lemma}{Lemma}
\newtheorem{theorem}{Theorem}

\usepackage{amsmath,amssymb,amsfonts}
\usepackage[caption=false,font=footnotesize]{subfig}
 \usepackage{xcolor}

\usepackage{tabularx} % 确保在导言部分添加该包
\usepackage{makecell} % 确保导言部分添加这个包
\usepackage{algorithm}
\usepackage{pgfplots}
\usepackage{pgfplotstable}
\usepackage[
    top=1.6cm,
    bottom=1.625cm,
    left=1.625cm,
    right=1.625cm
]{geometry}
\usetikzlibrary{arrows.meta}
\pgfplotsset{compat=1.18}
\usepackage[noend]{algpseudocode}
\makeatletter
\newcommand{\algmargin}{\the\ALG@thistlm}
\makeatother
\algnewcommand{\parState}[1]{\State%
  \parbox[t]{\dimexpr\linewidth-\algmargin\relax}{%
    \raggedright\strut #1\strut}}
\algrenewcommand{\algorithmiccomment}[1]{\quad$\triangleright$ #1}
\usepackage[hidelinks,colorlinks=true, citecolor=red, linkcolor=blue, urlcolor=blue]{hyperref}
\usepackage{graphicx} % 必须要引入
\usepackage{orcidlink}
\usepackage{booktabs}   % \toprule \midrule \bottomrule
\usepackage{multirow}   % \multirow
\usepackage{enumitem}
\usepackage{amsmath,graphicx,tikz}
\usetikzlibrary{arrows.meta,positioning,shapes.geometric,fit}

\makeatletter
\def\subsection{\@startsection{subsection}{2}{\z@}
{0.4ex plus 0.2ex minus 0.1ex}
{0.4ex plus 0.1ex}
{\normalfont\normalsize\itshape}}
\makeatother

\usepackage{textcomp}
\def\BibTeX{{\rm B\kern-.05em{\sc i\kern-.025em b}\kern-.08em
    T\kern-.1667em\lower.7ex\hbox{E}\kern-.125emX}}

\begin{document}

\title{Adaptive Frequency Trajectory Envelopes for Scheduling Low-Inertia Power Systems With Frequency Security Guarantees}

\author{%
{\linespread{0.5}\selectfont
Danyang Xu\textsuperscript{\scalebox{1.75}{\orcidlink{0009-0000-6070-2168}}},~\IEEEmembership{Graduate Student Member,~IEEE}, 
Zeyu Liu\textsuperscript{\scalebox{1.75}{\orcidlink{0000-0003-3742-765X}}},~\IEEEmembership{Member,~IEEE},
Zhongda Chu\textsuperscript{\scalebox{1.75}{\orcidlink{0000-0002-9429-9255
}}},~\IEEEmembership{Member,~IEEE},\\
Kai Hou\textsuperscript{\scalebox{1.75}{\orcidlink{0000-0003-3899-412X}}},~\IEEEmembership{Senior Member,~IEEE},
Hongjie Jia\textsuperscript{\scalebox{1.75}{\orcidlink{0000-0003-2907-2895}}},~\IEEEmembership{Senior Member,~IEEE}, and
Xiaodan Yu\textsuperscript{\scalebox{1.75}{\orcidlink{0000-0001-6423-4357}}},~\IEEEmembership{Member,~IEEE}
}
\thanks{
This work was supported by the National Natural Science Foundation of China under Grants 52507137 and 52622706.
\textit{(Corresponding author: Zeyu Liu; e-mail: tjulzy@tju.edu.cn)}}
\thanks{Danyang Xu,  Zeyu Liu, Zhongda Chu, Kai Hou, Hongjie Jia, and Xiaodan Yu are with the State Key Laboratory of Smart Power Distribution Equipment and System, Tianjin University, Tianjin 300072, China (e-mail: danyangxu@tju.edu.cn; tjulzy@tju.edu.cn; z\_chu@tju.edu.cn; khou@tju.edu.cn;  hjjia@tju.edu.cn; yuxd@tju.edu.cn).}

}

\IEEEaftertitletext{\vspace{-3.0em}}  % 控制标题与作者之间距离
\maketitle

\setlength{\abovedisplayskip}{1.25pt}
\setlength{\belowdisplayskip}{1.25pt}
\setlength{\abovedisplayshortskip}{1.2pt}
\setlength{\belowdisplayshortskip}{1.2pt}

\begin{abstract}
As renewable energy sources (RESs) progressively
displace synchronous generators (SGs), declining system
inertia makes it increasingly important to incorporate
post-contingency frequency dynamics into power system
scheduling.
This paper proposes an adaptive frequency trajectory
envelope (AFTE) method to construct a tractable inner
approximation of the frequency nadir (FN) constraint
directly from a high-order nonlinear system frequency
response (SFR) model that explicitly captures heterogeneous
unit dynamics, deadbands, and response saturation.
The proposed method constructs reference trajectories
that bound the rate of frequency decline at each
frequency deviation, thereby enabling the recursive
derivation of lower bounds on individual SG mechanical
power responses.
By exploiting positive invariance, we prove that,
for fixed reference trajectories, a finite set of
linear constraints guarantees continuous-time FN
security.
An iterative algorithm further reduces conservatism
by adaptively refining the reference trajectories.
Numerical results demonstrate that the proposed method
effectively ensures frequency security under all
contingencies.
\end{abstract}


\section{Introduction}\label{sec:intro}
\IEEEPARstart{W}{ith} the rapid expansion of renewable energy sources (RESs), their share of global installed generation capacity reached 49.5\% by the end of 2025~\cite{irena2026}.
As converter-interfaced RESs progressively displace conventional synchronous generators (SGs), declining system inertia poses increasing challenges to post-contingency frequency security~\cite{paturet}.
For example, during the April 2025 Iberian blackout, Spain's grid frequency dropped from 49 to 48~Hz in 1.44~s, triggering 8.5~GW of load shedding~\cite{entsoe2026}.
Therefore, enhancing post-contingency frequency security has become a critical objective in the operation of low-inertia power systems.

Recent efforts to enhance frequency security have
focused on developing advanced frequency control
strategies for inverter-based resources (IBRs)
~\cite{ademolaVSM,zhuInertiaEmulationFast2022}
and exploiting the frequency support capabilities
of diverse resources
~\cite{lundstromDistributionFeederScaleFast2021,hui2019equivalent,dozein2023virtual}.
However, effectively coordinating these heterogeneous
resources requires system-level scheduling.
Consequently, frequency-constrained scheduling (FCS),
which jointly optimizes energy dispatch and frequency
response provision, has attracted considerable attention.
A key challenge in FCS lies in incorporating
post-contingency frequency dynamics into scheduling
models.
While the initial rate of change of frequency (RoCoF)
and quasi-steady-state (QSS) frequency constraints
can be readily derived~\cite{paturet}, the highly
nonlinear relationship between the frequency nadir
(FN) and scheduling decisions makes it challenging
to formulate accurate and computationally tractable
FN constraints.

Early studies adopted simplified ramp-based models
to characterize the delivery of primary frequency
response (PFR).
Ch\'avez \emph{et al.}~\cite{chavezGovernorRateConstrainedOPF2014}
approximated the aggregate mechanical power response
as a linear ramp and derived FN constraints for
the optimal power flow problem.
Based on a similar approximation,
Teng \emph{et al.}~\cite{teng} incorporated
inertia-dependent frequency response requirements
into stochastic unit commitment (UC).
Badesa \emph{et al.}~\cite{badesa19,badesa}
further extended this approach to accommodate
multiple frequency response services with different
activation delays and delivery times.
However, ramp-based models oversimplify the dynamics
of PFR delivery.
In practice, frequency deviations drive the PFR,
which in turn shapes the subsequent evolution of
system frequency.
Neglecting this dynamic coupling can lead to
inaccurate FN estimates.

Alternatively, the system frequency response (SFR)
model retains the closed-loop coupling between
frequency dynamics and PFR~\cite{andersonLoworderSystemFrequency1990}.
However, the resulting analytical FN constraint
is highly nonlinear in the scheduling decisions.
To facilitate its integration into FCS, various
approximation methods have been developed, including
piecewise linearization (PWL)~\cite{ahmadiSecurityConstrainedUnitCommitment2014},
support vector machine (SVM) decision trees~\cite{xuEnhancingFrequencySecurity2025},
and conservative sparse neural networks with
asymmetric loss functions~\cite{sangConservativeSparseNeural2023}.
However, these methods generally lack rigorous
guarantees of FN security.
To address this issue, a safe inner approximation
has been constructed using the convex hull of
feasible samples by exploiting the convexity of
the FN security region with respect to system
inertia and damping~\cite{shenOptimalAllocationVirtual2023}.

Nevertheless, the above SFR-based methods generally rely on linear frequency response models, whose validity requires sufficient reserves to avoid response saturation.
For instance, the headroom required for droop control and virtual inertia is conservatively determined using the prescribed frequency deviation and RoCoF limits, respectively~\cite{shenOptimalAllocationVirtual2023}.
Such an approach may lead to excessive reserve
procurement, as the peak RoCoF magnitude and
the FN generally occur at different times, and
neither necessarily reaches its prescribed limit.
Recognizing this limitation, Chu and Teng~\cite{chuHeadroomGridService2026}
proposed a peak-to-peak control design that uses
invariant ellipsoids to jointly bound frequency
deviations and IBR power responses, thereby
reducing conservatism in reserve procurement.
However, this approach still requires sufficient headroom to ensure that the power response prescribed by the linear SFR model can be fully delivered without saturation.

Incorporating nonlinearities such as deadbands
and saturation into the SFR model further complicates
the analysis of frequency dynamics and the derivation
of analytical FN constraints.
To accommodate these nonlinearities, data-driven
approaches learn the nonlinear mapping from scheduling
decisions to frequency security metrics using
time-domain simulation data~\cite{zhangEncodingFrequencyConstraints2022}.
However, adequately sampling the high-dimensional
operating space remains challenging, particularly
near the frequency security boundary.
Simulation-assisted approaches iteratively incorporate
sensitivity-based cuts into scheduling
models~\cite{nakigandaResilientMicrogridScheduling2023}.
However, repeated time-domain simulations for security
verification and sensitivity calculation can incur
substantial computational costs.
Alternatively, frequency dynamics can be directly
embedded into scheduling models using the trapezoidal
rule~\cite{zhaoFrequencyStabilityConstrained2021},
finite differences~\cite{saberioskoueePrimaryFrequencySupport2021},
or Bernstein polynomials~\cite{zhouFrequencyStabilityConstrainedUnit2024}.
These methods typically introduce numerous auxiliary
variables and constraints, substantially increasing
the problem size.

Another approach constructs approximate frequency
trajectories to characterize the complex PFR dynamics
of individual units and derive FN constraints.
For instance, Li \emph{et al.}~\cite{liFrequencySecurityConstrained2024}
adopted a linear frequency trajectory, while
Xu \emph{et al.}~\cite{xuNoniterativeCoordinatedOptimal2026}
employed a quadratic frequency trajectory.
More recently, Yan \emph{et al.}~\cite{yanLinearExponentialDecayFrequency2026}
proposed a linear-exponential decay frequency curve.
Although these approaches improve computational
tractability, their coarse approximations of frequency
trajectories do not provide rigorous guarantees of
FN security.

To address these limitations, this paper proposes
an adaptive frequency trajectory envelope (AFTE)
method for accurately and efficiently incorporating
frequency security constraints into scheduling models,
enabling the coordinated optimization of heterogeneous
frequency support resources.
Table~\ref{tab:fn_comparison} compares the proposed
method with representative approaches in the literature.
The main contributions of this paper are threefold.

\begin{table}[!t]
\centering
\caption{Literature Comparison}
\label{tab:fn_comparison}
\footnotesize
\setlength{\tabcolsep}{1.5pt}
\renewcommand{\arraystretch}{1.20}
\begin{tabular*}{\columnwidth}{
@{\extracolsep{\fill}}
l@{\hspace{6pt}}
l@{\hspace{6pt}}
lcc@{}}
\toprule
Refs. & Method &  \makecell[l]{Dynamics\\model}  
& \makecell[c]{Security\\guarantee}
& \makecell[c]{Constraint\\form} \\
\midrule
\cite{chavezGovernorRateConstrainedOPF2014,teng,badesa19,badesa}
& Analytical & Ramp & $\checkmark$ & Linear/MIP \\
\midrule
\cite{ahmadiSecurityConstrainedUnitCommitment2014,xuEnhancingFrequencySecurity2025,sangConservativeSparseNeural2023}
& Data-driven & Linear SFR & $\times$ & Linear/MIP \\
\cite{shenOptimalAllocationVirtual2023,chuHeadroomGridService2026}
& Analytical & Linear SFR & $\checkmark$ & Linear \\
\midrule
\cite{zhangEncodingFrequencyConstraints2022}
& Data-driven & Nonlinear SFR & $\times$ & MIP \\
\cite{nakigandaResilientMicrogridScheduling2023}
& Simulation-assisted & Nonlinear SFR & $\checkmark$ & Linear \\
\cite{zhaoFrequencyStabilityConstrained2021,saberioskoueePrimaryFrequencySupport2021,zhouFrequencyStabilityConstrainedUnit2024}
& Discretization & Nonlinear SFR & $\checkmark$ & MIP \\
\cite{liFrequencySecurityConstrained2024,xuNoniterativeCoordinatedOptimal2026,yanLinearExponentialDecayFrequency2026}
& Analytical & Nonlinear SFR & $\times$ & Linear/MIP \\
\midrule
\textbf{This work}
& \textbf{Analytical}
& \textbf{Nonlinear SFR}
& $\checkmark$
& \textbf{Linear} \\
\bottomrule
\end{tabular*}
\par\smallskip
\begin{minipage}{\columnwidth}
\scriptsize
$\checkmark$ denotes a verified FN security
guarantee under the adopted frequency model. MIP indicates that additional binary variables are
required to linearize the FN constraint.
\end{minipage}
\end{table}

\begin{enumerate}
   \item \emph{Frequency Dynamics Modeling:}
    We formulate frequency security constraints directly
    from a high-order nonlinear SFR model without
    further simplifying the underlying dynamics.
    The model preserves the heterogeneous dynamic
    characteristics of individual units and explicitly
    accounts for deadbands and saturation.
  
    \item \emph{Frequency Security Constraints:}
    We propose frequency trajectory envelopes to bound
    the rate of frequency decline at each frequency
    deviation. For fixed envelopes, we derive linear
    frequency constraints and prove that they guarantee
    continuous-time FN security.

    \item \emph{Adaptive Envelope Optimization:}
    To reduce conservatism, we develop an iterative
    algorithm that alternates between mixed-integer
    linear programming (MILP)-based scheduling and
    envelope optimization via nested bisection.
    We prove that the algorithm generates a nonincreasing
    sequence of operating costs and terminates in
    finitely many iterations.
\end{enumerate}

The remainder of this paper is organized as follows.
Section~\ref{sec:problem} formulates the FCS problem.
Section~\ref{sec:pinc} introduces the AFTE method, and Section~\ref{sec:pinc_update}
describes the iterative algorithm.
Section~\ref{sec:case_study} presents the numerical results,
and Section~\ref{sec:conclusion} concludes the paper.

\section{Problem Formulation}\label{sec:problem}

% fig1_asfr.tex. Compile directly for a cropped picture with no caption.
% Preamble for \input in the document body:
%   \usepackage{amsmath,amssymb,graphicx,tikz}
%   \usetikzlibrary{arrows.meta}
% \input{Fig/fig1_asfr.tex} supplies the float, caption and label.
% Inside a figure environment it inserts only the artwork.
%   \begin{figure}[!htbp]
%     \centering
%     \input{Fig/fig1_asfr.tex}
%     \caption{...}\label{fig:asfr}
%   \end{figure}
\ifdefined\figure
  \def\AFTEfitAsfr{\resizebox{\columnwidth}{!}}
  \ifcsname @captype\endcsname
    \let\AFTEfinishAsfr\relax
  \else
    \begin{figure}[!htbp]
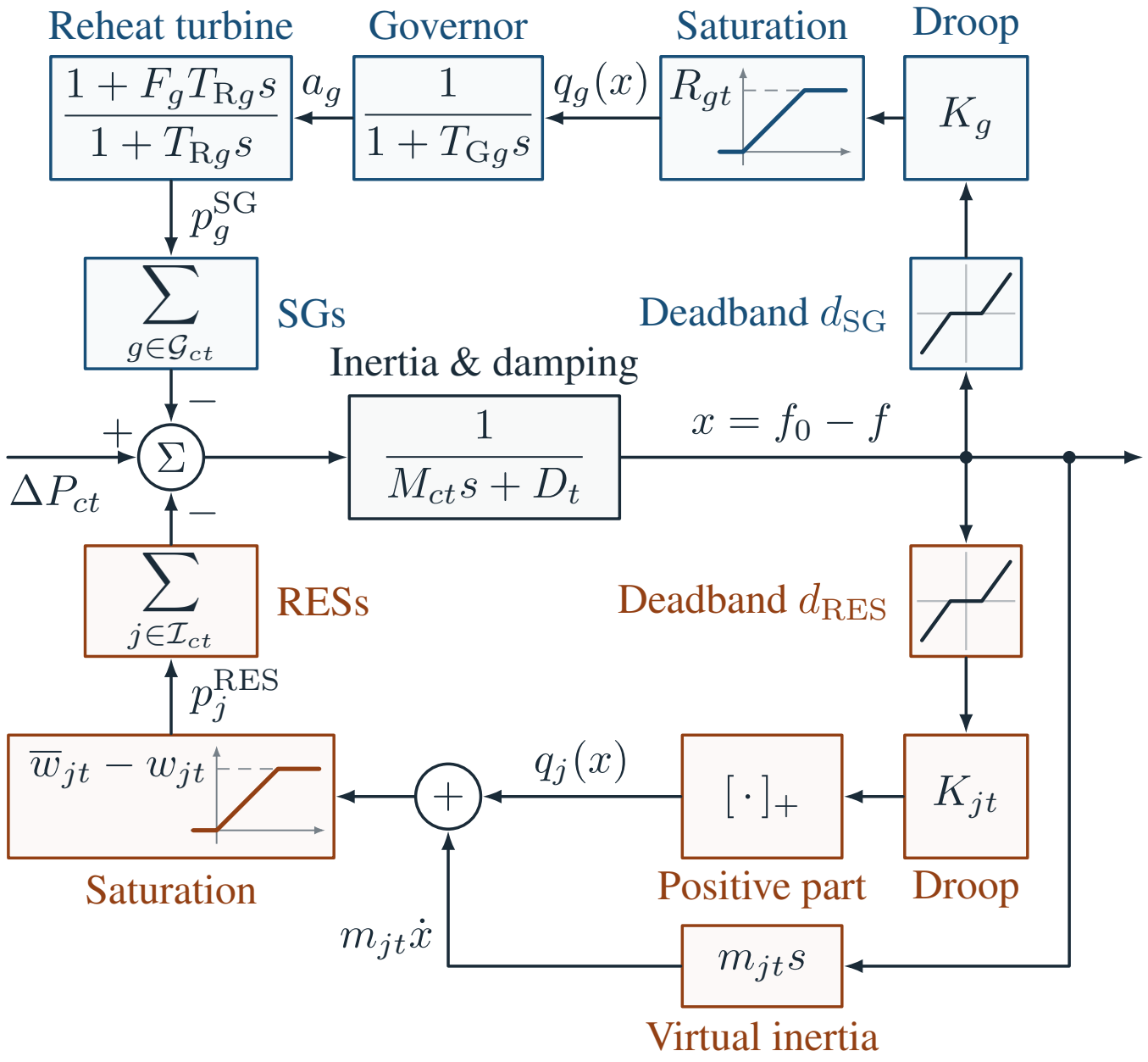

    \centering
    \def\AFTEfinishAsfr{%
      \caption{Nonlinear SFR  model for generation outage $c$ during scheduling
      interval~$t$. Here, $s$ is the Laplace variable.}
      \label{fig:asfr}
      \end{figure}}
  \fi
\else
  \documentclass[10pt,border=2pt]{standalone}
  \usepackage{amsmath,amssymb,graphicx,tikz}
  \usetikzlibrary{arrows.meta}
  \renewcommand{\rmdefault}{ptm}
  % Standalone output uses the drawing's natural bounds.
  \let\AFTEfitAsfr\relax
  \def\AFTEfinishAsfr{\end{document}}
  \begin{document}
\fi
\begingroup
\AFTEfitAsfr{%
\begingroup%
\definecolor{ink}{HTML}{1A2B38}%
\definecolor{sg}{HTML}{184F78}%
\definecolor{res}{HTML}{934014}%
\begin{tikzpicture}[
  x=1mm,y=1mm,line join=round,
  every node/.style={font=\fontsize{9.7}{10.8}\selectfont,
    text=ink,inner sep=0pt,outer sep=0pt},
  wire/.style={draw=ink,line width=.69pt,line cap=round},
  flow/.style={wire,-{Latex[length=1.57mm,width=1.14mm]}},
  block/.style={draw=#1,fill=#1!3!white,line width=.68pt,
    minimum height=10mm,outer sep=.34pt},
  adder/.style={wire,circle,fill=white,minimum size=5.3mm,outer sep=.35pt},
  axis/.style={draw=ink!60,line width=.38pt,-{Latex[length=.9mm,width=.68mm]}},
  sig/.style={above=.95mm}
]
\path[use as bounding box] (0,-49.1) rectangle (93.4,37.1);

% Symmetric deadband with two parallel inclined segments.
\def\AFdead#1#2#3#4{%
  \node[block=#2,minimum width=9mm,minimum height=9mm] (#1) at (78.5,#3) {};
  \node[anchor=east,text=#2] at (72.3,#3) {Deadband $#4$};
  \begin{scope}[shift={(#1.center)}]
    \draw[ink!32,line width=.45pt] (-4,0)--(4,0) (0,-4)--(0,4);
    \draw[ink,line width=.84pt,line cap=round]
      (-3.6,-3.2)--(-1.28,0)--(1.28,0)--(3.6,3.2);
  \end{scope}}
% The lower plateau is zero. The label marks the upper plateau.
\def\AFsat#1#2#3#4{%
  \begin{scope}[shift={(#1.center)},xshift=#2mm]
    \draw[axis] (0,-3.85)--(0,4.15);
    \draw[axis] (-2.1,-2.75)--(8.85,-2.75);
    \draw[ink!55,densely dashed,line width=.38pt] (0,2.25)--(5,2.25);
    \draw[#3,line width=1pt,line cap=round]
      (-1.9,-2.75)--(0,-2.75)--(5,2.25)--(8.35,2.25);
    \node[anchor=east] at (-.72,2.25) {$#4$};
  \end{scope}}

% Common swing equation and frequency feedback.
\node[adder] (net) at (13.8,0) {$\Sigma$};
\node[block=ink,minimum width=22mm] (sw) at (39.3,0)
  {$\dfrac{1}{M_{ct}s+D_t}$};
\node at (39.3,7.45) {Inertia \& damping};
\coordinate (x) at (78.5,0);
\coordinate (tap) at (86.9,0);
\draw[flow] (.5,0)--(net.west);
\node at (4.4,-2.95) {$\Delta P_{ct}$};
\node at (9.45,1.95) {$+$};
\draw[flow] (net.east)--(sw.west);
\draw[flow] (sw.east)--(tap)--++(6.05,0);
\node at (64.3,2.8) {$x=f_0-f$};

% SG feedback path.
\AFdead{ds}{sg}{11.7}{d_{\mathrm{SG}}}
\node[block=sg,minimum width=10mm] (ks) at (78.5,27.6) {$K_g$};
\node[block=sg,minimum width=16.5mm] (rs) at (61.9,27.6) {};
\AFsat{rs}{-1.55}{sg}{R_{gt}}
\node[block=sg,minimum width=15.35mm] (gov) at (36.35,27.6)
  {$\dfrac{1}{1+T_{\mathrm{G}g}s}$};
\node[block=sg,minimum width=19.6mm] (tur) at (13.8,27.6)
  {$\dfrac{1+F_gT_{\mathrm{R}g}s}{1+T_{\mathrm{R}g}s}$};
\node[block=sg,minimum width=14mm,minimum height=9mm] (gs) at (13.8,11.7)
  {$\displaystyle\sum_{g\in\mathcal G_{ct}}$};
\foreach \u/\name in {13.8/Reheat turbine,36.35/Governor,
                      61.9/Saturation,78.5/Droop}
  \node[text=sg] at (\u,35.15) {\name};
\node[text=sg,anchor=west] at (22.4,11.7) {SGs};
\draw[flow] (x)--(ds.south);
\draw[flow] (ds.north)--(ks.south);
\draw[flow] (ks.west)--(rs.east);
\draw[flow] (rs.west)--node[sig] {$q_g(x)$} (gov.east);
\draw[flow] (gov.west)--node[sig] {$a_g$} (tur.east);
\draw[flow] (tur.south)--(gs.north);
\node[anchor=west] at (15.4,19.4) {$p_g^{\mathrm{SG}}$};
\draw[flow] (gs.south)--(net.north);
\node at (16.35,4.55) {$-$};

% RES droop and unfiltered virtual inertia with shared saturation.
\AFdead{dr}{res}{-11.7}{d_{\mathrm{RES}}}
\node[block=res,minimum width=10mm] (kr) at (78.5,-27.6) {$K_{jt}$};
\node[block=res,minimum width=13mm] (pos) at (61.9,-27.6) {$[\,\cdot\,]_+$};
\node[adder] (add) at (36.35,-27.6) {$+$};
\node[block=res,minimum width=26.5mm] (head) at (13.8,-27.6) {};
\AFsat{head}{3.7}{res}{\overline w_{jt}-w_{jt}}
\node[block=res,minimum width=14mm,minimum height=9mm] (js) at (13.8,-11.7)
  {$\displaystyle\sum_{j\in\mathcal I_{ct}}$};
\node[text=res,anchor=west] at (22.4,-11.7) {RESs};
\node[text=res] at (13.8,-35.15) {Saturation};
\node[text=res] at (61.9,-35.15) {Positive part};
\node[text=res] at (78.5,-35.15) {Droop};
\draw[flow] (x)--(dr.north);
\draw[flow] (dr.south)--(kr.north);
\draw[flow] (kr.west)--(pos.east);
\draw[flow] (pos.west)--node[sig] {$q_j(x)$} (add.east);
\draw[flow] (add.west)--(head.east);
\draw[flow] (head.north)--(js.south);
\node[anchor=west] at (15.4,-19.4) {$p_j^{\mathrm{RES}}$};
\draw[flow] (js.north)--(net.south);
\node at (16.35,-4.55) {$-$};
\node[block=res,minimum width=13mm,minimum height=6.6mm]
  (vi) at (61.9,-41.4) {$m_{jt}s$};
\node[text=res,below=1.1mm] at (vi.south) {Virtual inertia};
\draw[flow] (tap)|-(vi.east);
\draw[flow] (vi.west)-|(add.south);
\node[anchor=east] at (35.15,-39.2) {$m_{jt}\dot x$};
\foreach \p in {x,tap} \fill[ink] (\p) circle (.52mm);
\end{tikzpicture}%
\endgroup%
}%
\endgroup
\AFTEfinishAsfr

This section formulates a multi-period FCS problem
for a power system comprising SGs and RESs.
The system frequency dynamics following $N-1$
generation outages are first modeled to derive
the corresponding frequency security constraints,
which are then incorporated into a UC model.

\subsection{Frequency Dynamics Modeling}
\label{sec:frequency_dynamics}

For a generation outage $c$ during scheduling interval~$t$,
the nonlinear SFR  model,
as illustrated in Fig.~\ref{fig:asfr}, is governed by
the swing equation
\begin{equation}
M_{ct}\dot{x}+D_t x
=\Delta P_{ct}
-\sum_{g\in\mathcal G_{ct}}p_g^{\mathrm{SG}}
-\sum_{j\in\mathcal I_{ct}}p_j^{\mathrm{RES}}.
\label{eq:fd_swing}
\end{equation}
Here, $\tau$ is the elapsed time in seconds since the outage,
$x(\tau)=f_0-f(\tau)$ is the frequency drop from the nominal
frequency $f_0$, and $D_t\ge0$ is the load damping coefficient.
An overdot denotes differentiation with respect to $\tau$.
The sets $\mathcal G_{ct}$ and $\mathcal I_{ct}$ denote
the surviving online SGs and
RESs,
respectively.
The variables $p_g^{\mathrm{SG}}$ and $p_j^{\mathrm{RES}}$
denote incremental power outputs relative to the
pre-contingency dispatch.

For each $N-1$ contingency, the power deficit equals
the scheduled output of the disconnected resource,
\begin{equation}
\Delta P_{ct}=
\begin{cases}
P_{gt}, & \text{if SG }g\text{ trips},\\
w_{jt}, & \text{if RES plant }j\text{ trips}.
\end{cases}
\label{eq:fd_loss}
\end{equation}
The remaining synchronous inertia coefficient is
\begin{equation}
M_{ct}=\frac{2}{f_0}
\sum_{g\in\mathcal G_{ct}}H_g\overline P_g>0,
\label{eq:fd_inertia}
\end{equation}
where $H_g$ and $\overline P_g$ are the inertia constant
and rated power of SG~$g$, respectively.

Both SGs and RESs provide PFR through droop control with frequency deadbands.
The SG droop command is further limited by its
scheduled PFR reserve.
Defining $[z]_+=\max\{z,0\}$, the corresponding droop
commands are expressed as
\begin{subequations}\label{eq:fd_droop}
\begin{gather}
q_g(x)=\min\{R_{gt},K_g[x-d_{\mathrm{SG}}]_+\},
\label{eq:fd_sg_command}\\
q_j(x)=K_{jt}[x-d_{\mathrm{RES}}]_+.
\label{eq:fd_res_command}
\end{gather}
\end{subequations}
The parameters $d_{\mathrm{SG}}$ and $d_{\mathrm{RES}}$
denote the deadband thresholds of SGs and RESs,
respectively.
The SG droop gain $K_g\ge0$ is fixed, whereas the RES
droop gain $K_{jt}\ge0$ and the SG PFR reserve $R_{gt}$
are scheduling variables.

For SG~$g$, the governor and reheat turbine dynamics
are described by
\begin{subequations}\label{eq:fd_sg}
\begin{gather}
T_{\mathrm{G}g}\dot{a}_g
=q_g(x)-a_g,
\label{eq:fd_governor}\\
T_{\mathrm{R}g}\dot{b}_g
=a_g-b_g,
\label{eq:fd_reheat}\\
p_g^{\mathrm{SG}}
=F_g a_g+(1-F_g)b_g,
\label{eq:fd_mechanical}
\end{gather}
\end{subequations}
where $a_g$ and $b_g$ denote the governor output and
the reheat state, respectively.
The governor time constant $T_{\mathrm{G}g}$,
the reheat time constant $T_{\mathrm{R}g}$, and the
high-pressure turbine power fraction $F_g$ are known
and may differ across SGs.
The initial conditions are
$x(0)=a_g(0)=b_g(0)=0$ for all
$g\in\mathcal G_{ct}$.

For RESs, we assume that the response time constants of
both virtual inertia and droop control are
negligible~\cite{chuHeadroomGridService2026,liFrequencySecurityConstrained2024}.
Since the two services share the available power headroom, the incremental power output of RES plant~$j$ is given by
\begin{subequations}\label{eq:fd_res}
\begin{gather}
p_j^{\mathrm{RES}}
=\min\{\overline w_{jt}-w_{jt},
[q_j(x)+m_{jt}\dot{x}]_+\},
\label{eq:fd_res_power}\\
m_{jt}=\frac{2S_jH_{jt}^{\mathrm V}}{f_0},
\label{eq:fd_vi}
\end{gather}
\end{subequations}
where $\overline w_{jt}$ is the available power,
$S_j$ is the rated power, and $H_{jt}^{\mathrm V}\ge0$
is the scheduled virtual inertia constant of RES plant~$j$.

\subsection{Frequency Constraint Modeling}
\label{sec:frequency_constraints}

For each generation outage $c$ in scheduling interval~$t$,
we limit the magnitude of the initial rate of change of
frequency (RoCoF) to $\rho$~Hz/s. The lower bounds on the
quasi-steady-state (QSS) frequency and the frequency nadir
are $f_0-\delta_{\mathrm Q}$ and $f_0-\delta_{\mathrm N}$,
respectively.

\subsubsection{Initial RoCoF}

Immediately after the outage, $x(0^+)=0$ and
$p_g^{\mathrm{SG}}(0^+)=q_j(0)=0$ for all surviving units.
The RES virtual inertia response can be nonzero.
Accounting for its saturation, the initial frequency
drop rate satisfies
\begin{equation}
\dot x(0^+)=
\frac{\Delta P_{ct}
-\displaystyle\sum_{j\in\mathcal I_{ct}}
\min\left\{\overline w_{jt}-w_{jt},
m_{jt}\dot x(0^+)\right\}}
{M_{ct}}.
\label{eq:initial_rocof}
\end{equation}
Since the right-hand side of~\eqref{eq:initial_rocof}
is nonincreasing in $\dot x(0^+)$, the initial RoCoF
constraint $\dot x(0^+)\le\rho$ is equivalent to
\begin{equation}
\frac{\Delta P_{ct}
-\displaystyle\sum_{j\in\mathcal I_{ct}}
\min\left\{\overline w_{jt}-w_{jt},m_{jt}\rho\right\}}
{M_{ct}}
\le\rho.
\label{eq:rocof_constraint}
\end{equation}

\subsubsection{Quasi-Steady-State Frequency}
At the QSS operating point, $\dot x=\dot a_g=\dot b_g=0$.
It follows from~\eqref{eq:fd_sg} that
$p_g^{\mathrm{SG}}=q_g(x_{\mathrm Q})$, where $x_{\mathrm Q}$
denotes the QSS frequency drop.
Since the virtual inertia response vanishes,
\eqref{eq:fd_res_power} reduces to
\begin{equation}
p_j^{\mathrm{RES}}
=\min\{\overline w_{jt}-w_{jt},q_j(x_{\mathrm Q})\}.
\label{eq:fc_qss_res}
\end{equation}
Hence, $x_{\mathrm Q}\le\delta_{\mathrm Q}$ is equivalent to
\begin{equation}
\begin{aligned}
\Delta P_{ct}
&\le D_t\delta_{\mathrm Q}
+\sum_{g\in\mathcal G_{ct}}q_g(\delta_{\mathrm Q})\\
&\quad+\sum_{j\in\mathcal I_{ct}}
\min\{\overline w_{jt}-w_{jt},q_j(\delta_{\mathrm Q})\}.
\end{aligned}
\label{eq:fc_qss}
\end{equation}

\subsubsection{Frequency Nadir}
The post-contingency frequency must satisfy
$f(\tau)\ge f_0-\delta_{\mathrm N}$ for all $\tau\ge 0$.
Equivalently,
\begin{equation}
x_{\mathrm N}=\sup_{\tau\ge 0}x(\tau)
\le\delta_{\mathrm N}.
\label{eq:fc_nadir}
\end{equation}
% If the frequency nadir occurs at a finite time
% $\tau_{\mathrm{nad}}>0$, then $\dot x(\tau_{\mathrm{nad}})=0$.
% Accordingly, the virtual inertia response vanishes,
% and the RES power output is determined by its droop
% command and available power headroom.
% Substituting~\eqref{eq:fd_res_power}
% into~\eqref{eq:fd_swing} yields
% \begin{equation}
% \begin{aligned}
% \Delta P_{ct}
% =D_t x_{\mathrm N}
% +\sum_{g\in\mathcal G_{ct}}
% p_g^{\mathrm{SG}}(\tau_{\mathrm{nad}})
% +\sum_{j\in\mathcal I_{ct}}
% \min\{\overline w_{jt}-w_{jt},q_j(x_{\mathrm N})\}.
% \end{aligned}
% \label{eq:fc_nadir_balance}
% \end{equation}
% Although the virtual inertia response vanishes at the
% frequency nadir, it affects the preceding frequency
% trajectory and hence the mechanical power delivered
% by each SG at $\tau_{\mathrm{nad}}$.
% Due to the governor and reheat turbine dynamics,
% $p_g^{\mathrm{SG}}(\tau_{\mathrm{nad}})$ generally differs
% from $q_g(x_{\mathrm N})$ and depends on the entire
% frequency trajectory up to $\tau_{\mathrm{nad}}$.
% This trajectory dependence complicates the explicit
% characterization of the frequency nadir constraint.

\subsection{FCS Model}
\label{sec:uc}

The FCS model jointly optimizes the commitment,
power generation, and PFR reserves of SGs, as well as
the power generation, virtual inertia constants, and
droop gains of RESs, to minimize the total operating
cost while ensuring frequency security.
The FCS problem is formulated as follows.
\begin{subequations}\label{eq:uc}
\allowdisplaybreaks[4]
\begin{align}
\min_{\boldsymbol{\theta}}\quad
&\sum_{t\in\mathcal T}\left(
\sum_{g\in\mathcal G}C_{gt}^{\rm SG}
+\sum_{j\in\mathcal I}C_{jt}^{\rm RES}\right)
\label{eq:obj}\\
C_{gt}^{\rm SG}
&=c_g^0u_{gt}+c_g^P P_{gt}+c_g^R R_{gt}
+c_g^+y_{gt}+c_g^-z_{gt},
\label{eq:sgcost}\\
C_{jt}^{\rm RES}
&=c_j^{\rm cur}(\overline w_{jt}-w_{jt}),
\label{eq:rescost}\\
\mathrm{s.t.}\quad
&(\boldsymbol u_g,\boldsymbol y_g,\boldsymbol z_g)
\in\mathcal X_g^{\rm UC},
\label{eq:uc_logic}\\
&\underline P_g u_{gt}\le P_{gt}\le
\overline P_g u_{gt}-R_{gt},
\label{eq:sgpower}\\
&0\le R_{gt}\le\overline R_g u_{gt},
\label{eq:sgreserve}\\
&P_{gt}-P_{g,t-1}\le r_g^\uparrow u_{g,t-1}
+\overline P_g y_{gt},
\label{eq:rampup}\\
&P_{g,t-1}-P_{gt}\le r_g^\downarrow u_{gt}
+\overline P_g z_{gt},
\label{eq:rampdown}\\
&0\le w_{jt}\le\overline w_{jt},
\label{eq:respower}\\
&P_{bt}^{\rm inj}=\sum_{g\in\mathcal G_b}P_{gt}
+\sum_{j\in\mathcal I_b}w_{jt}-P_{bt}^{\rm L},
\label{eq:injection}\\
&\sum_{b\in\mathcal B}P_{bt}^{\rm inj}=0,
\label{eq:balance}\\
&-\overline F_\ell\le F_\ell^{\rm sh}
+\sum_{b\in\mathcal B}\mathrm{PTDF}_{\ell b}
P_{bt}^{\rm inj}\le\overline F_\ell,
\label{eq:flowlimit}\\
&\eqref{eq:rocof_constraint},\quad
\eqref{eq:fc_qss},\quad
\eqref{eq:fc_nadir},\quad
\forall c\in\mathcal C_t,\ t\in\mathcal T.
\label{eq:uc_frequency}
\end{align}
\end{subequations}

Here, $\mathcal T$, $\mathcal G$, $\mathcal I$,
$\mathcal B$, and $\mathcal L$ denote the sets of scheduling
intervals, SGs, RESs, buses, and transmission lines,
indexed by $t$, $g$, $j$, $b$, and $\ell$, respectively.
The vector $\boldsymbol{\theta}$ collects all scheduling
decisions.
Unless otherwise specified, the constraints apply to all
relevant indices.

The objective~\eqref{eq:obj} minimizes the total operating
cost, including the operating cost of SGs~\eqref{eq:sgcost}
and the curtailment cost of RESs~\eqref{eq:rescost}.
The binary variables $u_{gt}$, $y_{gt}$, and $z_{gt}$
represent the commitment, startup, and shutdown decisions
of SG $g$, respectively.
$P_{gt}$ and $R_{gt}$ denote its scheduled power output
and upward reserve, respectively.
The coefficients $c_g^0$, $c_g^P$, $c_g^R$, $c_g^+$,
and $c_g^-$ represent the no-load, generation, reserve,
startup, and shutdown costs, respectively.
For RES $j$, $\overline w_{jt}$ and $w_{jt}$ denote its
available and scheduled power outputs, respectively,
and $c_j^{\rm cur}$ is the curtailment cost.

Constraint~\eqref{eq:uc_logic} represents the
commitment logic of SG $g$, where
$\mathcal X_g^{\rm UC}$ defines the feasible set
of binary commitment, startup, and shutdown decisions
over the scheduling horizon, accounting for status
transitions, initial operating conditions, and
minimum up and down times.
Constraints~\eqref{eq:sgpower} and~\eqref{eq:sgreserve}
impose the generation and reserve limits of SGs, where
$\underline P_g$, $\overline P_g$, and $\overline R_g$
denote the minimum power output, maximum power output,
and PFR saturation limit, respectively.
Constraints~\eqref{eq:rampup} and~\eqref{eq:rampdown}
enforce the ramp-up and ramp-down limits
$r_g^\uparrow$ and $r_g^\downarrow$, respectively.
Constraint~\eqref{eq:respower} limits the scheduled RES
output to its available power.
Equation~\eqref{eq:injection} defines the net power injection
$P_{bt}^{\rm inj}$ at bus $b$, where $\mathcal G_b$ and
$\mathcal I_b$ denote the sets of SGs and RESs connected
to bus $b$, respectively, and $P_{bt}^{\rm L}$ denotes
the load demand.
Equation~\eqref{eq:balance} enforces the power
balance.
The transmission network is modeled using power transfer
distribution factors (PTDFs) in~\eqref{eq:flowlimit}, where $\mathrm{PTDF}_{\ell b}$
denotes the PTDF of line $\ell$ with respect to bus $b$,
$F_\ell^{\rm sh}$ is the fixed line-flow offset, and
$\overline F_\ell$ is the transmission capacity of line~$\ell$.
Constraints~\eqref{eq:uc_frequency} enforce the initial
RoCoF, QSS frequency, and FN limits under
each $N-1$ generation outage.
Here, $\mathcal C_t$ denotes the set of generation
outages in scheduling interval~$t$, including the loss
of any individual online SG or RES plant.

\section{Proposed AFTE Method}
\label{sec:pinc}

The main challenge in solving the FCS
problem~\eqref{eq:uc} lies in the FN
constraint~\eqref{eq:fc_nadir}.
Unlike the initial RoCoF and QSS frequency constraints,
the FN depends on the entire frequency
trajectory preceding its occurrence.
To address this challenge, we propose an AFTE method.
The basic idea is to construct a reference frequency
trajectory that bounds the rate of frequency decline
at each frequency deviation.
Based on this trajectory, lower bounds on the mechanical
power responses of SGs are derived recursively.
A set of sufficient conditions is then established to
guarantee FN security over the entire
post-contingency period.
For a fixed reference trajectory, these conditions admit
a linear formulation without introducing additional
binary variables.

For notational simplicity, the following derivations
consider a given generation outage $c$ during scheduling
interval~$t$. The indices $c$ and $t$ are omitted from
the newly introduced variables whenever unambiguous.

\subsection{Construction of the Reference Frequency Trajectory}
\label{sec:reference_trajectory}

Let $v=\dot{x}$ denote the rate of frequency decline.
According to~\eqref{eq:fd_swing}, the post-contingency
power balance can be rewritten as
\begin{equation}
\Delta P_{ct}
=\Phi(x,v)
+\sum_{g\in\mathcal G_{ct}}p_g^{\mathrm{SG}},
\label{eq:pinc_balance}
\end{equation}
where
\begin{equation}
\begin{aligned}
\Phi(x,v)
&=M_{ct}v+D_t x\\
&\quad+\sum_{j\in\mathcal I_{ct}}
\min\{\overline w_{jt}-w_{jt},
[q_j(x)+m_{jt}v]_+\}.
\end{aligned}
\label{eq:pinc_phi}
\end{equation}
The function $\Phi(x,v)$ 
is nondecreasing in $x$. Since $M_{ct}>0$, it is strictly
increasing in $v$ for any given $x$.

To ensure FN security, we seek a
nonnegative and nonincreasing reference function
$V(x)$ satisfying
\begin{equation}
\dot{x}\le V(x),\quad
0\le x\le\delta_{\mathrm N},
\label{eq:pinc_speed_bound}
\end{equation}
with boundary conditions
\begin{equation}
V(0)=\rho,\qquad
V(\delta_{\mathrm N})=0.
\label{eq:pinc_boundary}
\end{equation}
The first boundary condition is consistent with the
initial RoCoF limit, whereas the second ensures that
the frequency cannot decline further upon reaching
its admissible lower bound.

To construct $V(x)$, the admissible frequency drop
interval $[0,\delta_{\mathrm N}]$ is partitioned into
$N$ segments with $N+1$ nodes
\begin{equation}
0=\xi_0<\xi_1<\cdots<\xi_N=\delta_{\mathrm N}.
\label{eq:pinc_grid}
\end{equation}
The deadband thresholds $d_{\mathrm{SG}}$ and
$d_{\mathrm{RES}}$ within this interval are included
as partition nodes.

Let $V_k=V(\xi_k)$ denote the reference rate of
frequency decline at node $k$. The reference rates
satisfy
\begin{equation}
\rho=V_0\ge V_1\ge\cdots\ge V_{N-1}
\ge\varepsilon_v>0,\qquad V_N=0,
\label{eq:pinc_speed_order}
\end{equation}
where $\varepsilon_v$ is a small positive constant
that ensures finite reference durations.

Let $\sigma$ denote the elapsed time from the start of
reference segment~$k$. Within this segment, the reference
rate of frequency decline varies linearly with $\sigma$
according to
\begin{equation}
W_k(\sigma)
=V_k+\frac{V_{k+1}-V_k}{\ell_k}\sigma,
\quad 0\le\sigma\le\ell_k,
\label{eq:pinc_linear_speed}
\end{equation}
where $\ell_k$ denotes the reference duration of
segment $k$.
Integrating~\eqref{eq:pinc_linear_speed} gives the
corresponding reference frequency drop
\begin{equation}
X_k(\sigma)
=\xi_k+V_k\sigma
+\frac{V_{k+1}-V_k}{2\ell_k}\sigma^2.
\label{eq:pinc_quadratic_drop}
\end{equation}
Since $X_k(\ell_k)=\xi_{k+1}$, the reference duration
is obtained as
\begin{equation}
\ell_k=
\frac{2(\xi_{k+1}-\xi_k)}
{V_k+V_{k+1}}.
\label{eq:pinc_duration}
\end{equation}
The cumulative reference time at node $k$ is
\begin{equation}
\tau_0^{\mathrm{ref}}=0,\qquad
\tau_k^{\mathrm{ref}}=\sum_{i=0}^{k-1}\ell_i,
\quad k=1,\ldots,N.
\label{eq:pinc_reference_time}
\end{equation}
At reference time $\tau_k^{\mathrm{ref}}+\sigma$,
the frequency drop is $X_k(\sigma)$ and its rate is
$W_k(\sigma)=\mathrm{d}X_k(\sigma)/\mathrm{d}\sigma$.
The reference rate as a function of the frequency
drop is therefore defined implicitly by
\begin{equation}
V(X_k(\sigma))=W_k(\sigma).
\label{eq:pinc_reference}
\end{equation}

It follows from~\eqref{eq:pinc_speed_order}
and~\eqref{eq:pinc_quadratic_drop} that
$X_k(\sigma)$ is strictly increasing and concave in
$\sigma$ within each segment.
This property will be exploited to establish
continuous-time frequency security using a finite
number of constraints.

\subsection{Lower Bounds on SG Power Responses}
\label{sec:sg_lower_bound}

The reference duration $\ell_k$ determines the time
available for SGs to develop their mechanical power
responses as the frequency drop increases from
$\xi_k$ to $\xi_{k+1}$.
In this subsection, we derive recursive lower bounds
on these responses.

\subsubsection{Equivalent Representation of SG Dynamics}

According to~\eqref{eq:fd_sg}, the transfer function
from the droop command $q_g$ to the incremental
mechanical power $p_g^{\mathrm{SG}}$ is given by
\begin{equation}
G_g(s)=
\frac{1+F_gT_{\mathrm{R}g}s}
{(1+T_{\mathrm{G}g}s)(1+T_{\mathrm{R}g}s)}.
\label{eq:pinc_sg_tf}
\end{equation}
Partial fraction decomposition yields
\begin{equation}
G_g(s)=
\frac{\alpha_g}{1+T_{\mathrm{G}g}s}
+\frac{1-\alpha_g}{1+T_{\mathrm{R}g}s},
\label{eq:pinc_parallel}
\end{equation}
where
\begin{equation}
\alpha_g=
\frac{F_gT_{\mathrm{R}g}-T_{\mathrm{G}g}}
{T_{\mathrm{R}g}-T_{\mathrm{G}g}}.
\label{eq:pinc_alpha}
\end{equation}
Considering the typical parameter ranges of reheat
steam turbines reported in~\cite{shiAnalyticalMethodAggregate2018},
we assume that
\begin{equation}
0<T_{\mathrm{G}g}\le F_gT_{\mathrm{R}g}
<T_{\mathrm{R}g},\quad \forall g\in\mathcal G.
\label{eq:pinc_assumption}
\end{equation}
Under this assumption, both coefficients in
\eqref{eq:pinc_parallel} are nonnegative, i.e.,
$0\le\alpha_g\le1$.
Consequently, the SG dynamics can be equivalently
represented by two parallel first-order systems
\begin{subequations}\label{eq:pinc_sg_parallel}
\begin{gather}
T_{\mathrm{G}g}\dot a_g
=q_g(x)-a_g,
\label{eq:pinc_fast}\\
T_{\mathrm{R}g}\dot{\widetilde b}_g
=q_g(x)-\widetilde b_g,
\label{eq:pinc_slow}\\
p_g^{\mathrm{SG}}
=\alpha_g a_g+(1-\alpha_g)\widetilde b_g,
\label{eq:pinc_parallel_power}
\end{gather}
\end{subequations}
where $\widetilde b_g$ denotes the equivalent slow-branch
state with $\widetilde b_g(0)=0$.
Both branches are driven by the same droop command,
which incorporates the deadband and reserve saturation.

\subsubsection{Recursive Response Bounds}

Since $q_g(x)$ is nondecreasing in $x$, its minimum
value within segment $k$ is attained at the left
endpoint, i.e.,
\begin{equation}
q_g(x)\ge q_g(\xi_k)
=\min\{R_{gt},K_g[\xi_k-d_{\mathrm{SG}}]_+\}.
\label{eq:pinc_command_bound}
\end{equation}
Let $A_{gk}$ and $B_{gk}$ denote the candidate lower
bounds on $a_g$ and $\widetilde b_g$ at node $k$,
respectively.
By maintaining the droop command at its left-endpoint
value throughout each reference segment, we obtain
\begin{subequations}\label{eq:pinc_recursion}
\begin{align}
A_{g,k+1}
&=\beta_{\mathrm{G}g,k}A_{gk}
+(1-\beta_{\mathrm{G}g,k})q_g(\xi_k),
\label{eq:pinc_recursion_fast}\\
B_{g,k+1}
&=\beta_{\mathrm{R}g,k}B_{gk}
+(1-\beta_{\mathrm{R}g,k})q_g(\xi_k),
\label{eq:pinc_recursion_slow}
\end{align}
\end{subequations}
where $A_{g0}=B_{g0}=0$ and
\begin{equation}
\beta_{\lambda g,k}
=\exp\left(-\frac{\ell_k}{T_{\lambda g}}\right),
\quad \lambda\in\{\mathrm G,\mathrm R\}.
\label{eq:pinc_beta}
\end{equation}
The corresponding lower bound on the incremental
mechanical power at node $k$ is given by
\begin{equation}
\underline p_{gk}^{\mathrm{SG}}
=\alpha_g A_{gk}+(1-\alpha_g)B_{gk}.
\label{eq:pinc_sg_bound}
\end{equation}

\subsection{Sufficient Condition for Frequency Nadir Security}
\label{sec:pinc_condition}

Based on the reference trajectory and the recursive
SG response bounds, the available power support at
node $k$ is characterized by
\begin{equation}
L_k=\Phi(\xi_k,V_k)
+\sum_{g\in\mathcal G_{ct}}
\underline p_{gk}^{\mathrm{SG}}.
\label{eq:pinc_support}
\end{equation}
The following theorem establishes a sufficient
condition for the FN constraint.

\begin{theorem}
\label{thm:pinc}
For a given reference trajectory satisfying
\eqref{eq:pinc_grid}--\eqref{eq:pinc_reference},
the frequency nadir constraint~\eqref{eq:fc_nadir}
is satisfied if
\begin{equation}
\Delta P_{ct}\le
\Phi(\xi_k,V_k)
+\sum_{g\in\mathcal G_{ct}}
\underline p_{gk}^{\mathrm{SG}},
\quad k=0,\ldots,N.
\label{eq:pinc_condition}
\end{equation}
\end{theorem}

\begin{proof}
\emph{i) Segmentwise concavity.}

Let $A_g(x)$ and $B_g(x)$ denote the continuous
extensions of the recursive response bounds.
Within segment $k$, setting $q_{gk}=q_g(\xi_k)$
gives
\begin{subequations}\label{eq:pinc_continuous}
\begin{align}
A_g(X_k(\sigma))
&=q_{gk}+(A_{gk}-q_{gk})
e^{-\sigma/T_{\mathrm{G}g}},\\
B_g(X_k(\sigma))
&=q_{gk}+(B_{gk}-q_{gk})
e^{-\sigma/T_{\mathrm{R}g}}.
\end{align}
\end{subequations}
Since $A_{gk},B_{gk}\le q_{gk}$, both response
bounds are nondecreasing and concave in $\sigma$.
Consequently, their nonnegative weighted sum
\begin{equation}
\underline p_g^{\mathrm{SG}}(x)
=\alpha_g A_g(x)+(1-\alpha_g)B_g(x)
\end{equation}
is also concave along each reference segment.

Furthermore, $X_k(\sigma)$ is concave and
$W_k(\sigma)$ is nonnegative and affine.
Since the deadband thresholds are included in the
partition nodes, the RES droop commands are concave
within each segment.
The shared power saturation preserves this concavity.
Therefore, the total reference power support
\begin{equation}
L(x)=\Phi(x,V(x))
+\sum_{g\in\mathcal G_{ct}}
\underline p_g^{\mathrm{SG}}(x)
\label{eq:pinc_continuous_support}
\end{equation}
is concave as a function of $\sigma$ when evaluated at $x=X_k(\sigma)$.
It follows from~\eqref{eq:pinc_condition} that
\begin{equation}
L(X_k(\sigma))
\ge\min\{L_k,L_{k+1}\}
\ge\Delta P_{ct}.
\label{eq:pinc_segment_bound}
\end{equation}

\emph{ii) Positive invariance.}

Consider the region
\begin{equation}
\mathcal S=
\left\{
(x,\boldsymbol a,\widetilde{\boldsymbol b})
\;\middle|\;
\begin{aligned}
x&\le\delta_{\mathrm N},\\
a_g&\ge A_g(x),\\
\widetilde b_g&\ge B_g(x),
\quad\forall g\in\mathcal G_{ct}
\end{aligned}
\right\},
\label{eq:pinc_safe_region}
\end{equation}
where $A_g(x)$ and $B_g(x)$ are extended by zero
for $x\le0$.

Within $\mathcal S$, for $0\le x\le\delta_{\mathrm N}$,
we have
\begin{equation}
\begin{aligned}
\Phi(x,\dot x)
&=\Delta P_{ct}
-\sum_{g\in\mathcal G_{ct}}p_g^{\mathrm{SG}}
\le\Delta P_{ct}
-\sum_{g\in\mathcal G_{ct}}
\underline p_g^{\mathrm{SG}}(x)\\
&\le\Phi(x,V(x)).
\end{aligned}
\end{equation}
Since $\Phi(x,v)$ is strictly increasing in $v$,
\begin{equation}
\dot x\le V(x).
\label{eq:pinc_actual_speed}
\end{equation}

For either parallel branch, let $(r,h,T)$ denote
$(a_g,A_g,T_{\mathrm{G}g})$ or
$(\widetilde b_g,B_g,T_{\mathrm{R}g})$.
For $\xi_k<x<\xi_{k+1}$, \eqref{eq:pinc_continuous} gives
\begin{equation}
TV(x)h'(x)=q_g(\xi_k)-h(x).
\label{eq:pinc_bound_derivative}
\end{equation}
At the boundary $r=h(x)$, using $h'(x)\ge0$
and~\eqref{eq:pinc_actual_speed}, we obtain
\begin{equation}
\begin{aligned}
T\frac{\mathrm d}{\mathrm d\tau}(r-h(x))
&=q_g(x)-h(x)-Th'(x)\dot x\\
&\ge q_g(x)-h(x)-Th'(x)V(x)\\
&=q_g(x)-q_g(\xi_k)
\ge0.
\end{aligned}
\label{eq:pinc_invariance}
\end{equation}
At interior partition nodes, the corresponding
one-sided derivatives are taken in the direction
of motion.
For $x\le0$, both branch states remain nonnegative.
At $x=\delta_{\mathrm N}$, we have
$\dot x\le V(\delta_{\mathrm N})=0$,
and any branch state in contact with its lower
bound has a nonnegative derivative.

Thus, the system dynamics are tangent to or point
inward at the boundary of $\mathcal S$.
Since the initial state belongs to $\mathcal S$,
the region is positively invariant, which guarantees
$x(\tau)\le\delta_{\mathrm N}$ for all $\tau\ge0$.
\end{proof}

\subsection{Linear Reformulation of the AFTE}
\label{sec:pinc_linearization}

For a fixed reference trajectory, the segment durations
$\ell_k$ and response coefficients $\beta_{\lambda g,k}$
are constants.
Therefore, the recursive SG response bounds can be
expressed as linear combinations of the droop commands
at preceding nodes, allowing the elimination of the
intermediate dynamic states.

Recursively expanding~\eqref{eq:pinc_recursion}
and substituting the resulting expressions
into~\eqref{eq:pinc_sg_bound} yields
\begin{equation}
\underline p_{gk}^{\mathrm{SG}}
=\sum_{i=0}^{k-1}\gamma_{gki}q_g(\xi_i),
\label{eq:pinc_elimination}
\end{equation}
where
\begin{subequations}\label{eq:pinc_weights}
\begin{align}
\gamma_{gki}
&=\alpha_g\gamma_{\mathrm{G}g,ki}
+(1-\alpha_g)\gamma_{\mathrm{R}g,ki},
\label{eq:pinc_weight_total}\\
\gamma_{\lambda g,ki}
&=(1-\beta_{\lambda g,i})
\prod_{h=i+1}^{k-1}\beta_{\lambda g,h},
\label{eq:pinc_weight_branch}
\end{align}
\end{subequations}
for $\lambda\in\{\mathrm G,\mathrm R\}$ and $0\le i<k$,
where an empty product equals one.
Since $0<\beta_{\lambda g,h}<1$ and $0\le\alpha_g\le1$,
all coefficients $\gamma_{gki}$ are nonnegative and can be
calculated prior to optimization.

To account for response saturation, we introduce
nonnegative auxiliary variables $Q_{gk}$ and $U_{jk}$
for the SG droop commands and RES power responses
at each partition node, respectively.
Their admissible ranges are given by
\begin{subequations}\label{eq:pinc_aux}
\begin{gather}
0\le Q_{gk}\le R_{gt},
\label{eq:pinc_q_reserve}\\
Q_{gk}\le K_g[\xi_k-d_{\mathrm{SG}}]_+u_{gt},
\label{eq:pinc_q_droop}\\
0\le U_{jk}\le\overline w_{jt}-w_{jt},
\label{eq:pinc_u_headroom}\\
U_{jk}\le K_{jt}[\xi_k-d_{\mathrm{RES}}]_+
+m_{jt}V_k.
\label{eq:pinc_u_response}
\end{gather}
\end{subequations}
Since $\xi_k$ and $V_k$ are fixed,
all constraints in~\eqref{eq:pinc_aux} are linear.

Accordingly, constraint~\eqref{eq:pinc_condition}
can be reformulated as
\begin{equation}
\begin{aligned}
\Delta P_{ct}
&\le M_{ct}V_k+D_t\xi_k
+\sum_{g\in\mathcal G_{ct}}
\sum_{i=0}^{k-1}\gamma_{gki}Q_{gi}
+\sum_{j\in\mathcal I_{ct}}U_{jk},
\end{aligned}
\label{eq:pinc_linear}
\end{equation}
for all $k=0,\ldots,N$.
At $k=0$, the SG response term vanishes, and
\eqref{eq:pinc_linear} together with
\eqref{eq:pinc_u_headroom} and
\eqref{eq:pinc_u_response} is equivalent to the
initial RoCoF constraint~\eqref{eq:rocof_constraint}.

Since $\gamma_{gki}\ge0$, the right-hand side
of~\eqref{eq:pinc_linear} is nondecreasing in all
auxiliary variables.
Consequently, any feasible auxiliary variables
satisfying~\eqref{eq:pinc_aux} and~\eqref{eq:pinc_linear}
guarantee the original node conditions
in~\eqref{eq:pinc_condition}.
Conversely, whenever~\eqref{eq:pinc_condition} holds,
the auxiliary variables can be assigned their
corresponding maximum admissible values.
Therefore, the linear reformulation introduces
no additional conservatism for a fixed reference
trajectory.

Similarly, the QSS frequency constraint~\eqref{eq:fc_qss}
can be reformulated as
\begin{equation}
\Delta P_{ct}
\le D_t\delta_{\mathrm Q}
+\sum_{g\in\mathcal G_{ct}}Q_g^{\mathrm Q}
+\sum_{j\in\mathcal I_{ct}}U_j^{\mathrm Q},
\label{eq:pinc_qss_linear}
\end{equation}
where $Q_g^{\mathrm Q}$ and $U_j^{\mathrm Q}$
are auxiliary variables subject to
\eqref{eq:pinc_aux} evaluated at
$(\xi_k,V_k)=(\delta_{\mathrm Q},0)$.

% Add the following commands to the preamble if needed.
% \newtheorem{proposition}{Proposition}
% \usetikzlibrary{arrows.meta,positioning,shapes.geometric}

% Required TikZ libraries:
% \usetikzlibrary{arrows.meta,positioning,shapes.geometric}

\section{Adaptive Update of the Reference Trajectory}
\label{sec:pinc_update}

Although the proposed AFTE guarantees continuous-time
frequency security for a fixed reference trajectory,
its conservatism depends on the selection of the
reference rates $\boldsymbol V=[V_0,\ldots,V_N]^{\mathsf T}$.
A higher reference rate increases the instantaneous
inertial contribution but shortens the duration available
for SGs to develop their mechanical power responses.
Conversely, a lower reference rate allows more time
for SGs to respond but reduces the instantaneous
inertial contribution.
To balance these two effects, we develop an adaptive
method that alternates between scheduling optimization
and reference trajectory optimization.
The former minimizes the total operating cost for
fixed reference trajectories, whereas the latter
reduces the conservatism of the AFTE by maximizing
the certified security margin for a fixed scheduling
solution.

\subsection{Formulation of Reference Trajectory Optimization}

Let $\boldsymbol{\theta}^{(r)}$ denote the scheduling
solution obtained at iteration $r$.
For each contingency $c$ and scheduling interval $t$,
the constraint~\eqref{eq:pinc_condition} requires the power
support at every partition node to cover the generation
loss $\Delta P_{ct}^{(r)}$.
Therefore, the maximum power deficit certified by a
given reference trajectory is determined by the node
with the minimum power support, i.e.,
\begin{equation}
L_{\min}(\boldsymbol{\theta}^{(r)},\boldsymbol V)
=\min_{k=0,\ldots,N}
L_k(\boldsymbol{\theta}^{(r)},\boldsymbol V).
\label{eq:pinc_certified_loss}
\end{equation}

Since $\Delta P_{ct}^{(r)}$ is fixed during the
reference trajectory update, maximizing $L_{\min}$
is equivalent to maximizing the certified security
margin $L_{\min}-\Delta P_{ct}^{(r)}$.
Accordingly, the reference trajectory optimization
problem is formulated as
\begin{equation}
\max_{\boldsymbol V\in\mathcal V}
\min_{k=0,\ldots,N}
L_k(\boldsymbol{\theta}^{(r)},\boldsymbol V),
\label{eq:pinc_update_problem}
\end{equation}
where $\mathcal V$ denotes the set of admissible
reference speed vectors satisfying~
\eqref{eq:pinc_speed_order}.

The following lemma establishes the relationship
between the certified power deficit and the actual
generation loss under reference trajectory updates.

\begin{lemma}
\label{lem:pinc_feasibility}
For any feasible scheduling solution
$\boldsymbol{\theta}^{(r)}$ under the current
reference trajectories $\boldsymbol V^{(r)}$,
the updated reference trajectories obtained
from~\eqref{eq:pinc_update_problem} satisfy
\begin{equation}
\begin{aligned}
&L_{\min}(\boldsymbol{\theta}^{(r)},
\boldsymbol V_{ct}^{(r+1)})
\ge
L_{\min}(\boldsymbol{\theta}^{(r)},
\boldsymbol V_{ct}^{(r)})
\ge\Delta P_{ct}^{(r)},
\quad\forall c,t.
\end{aligned}
\label{eq:pinc_feasibility_preservation}
\end{equation}
\end{lemma}

\begin{proof}
According to~\eqref{eq:pinc_condition},
the feasibility of $\boldsymbol{\theta}^{(r)}$
implies
\begin{equation}
L_k(\boldsymbol{\theta}^{(r)},
\boldsymbol V_{ct}^{(r)})
\ge\Delta P_{ct}^{(r)},
\quad\forall k,c,t.
\end{equation}
Taking the minimum over all partition nodes
yields
\begin{equation}
L_{\min}(\boldsymbol{\theta}^{(r)},
\boldsymbol V_{ct}^{(r)})
\ge\Delta P_{ct}^{(r)}.
\end{equation}

Furthermore, since $\boldsymbol V_{ct}^{(r)}
\in\mathcal V$, it is a feasible candidate for
the maximization problem~\eqref{eq:pinc_update_problem}.
The reference trajectory update therefore satisfies
\begin{equation}
L_{\min}(\boldsymbol{\theta}^{(r)},
\boldsymbol V_{ct}^{(r+1)})
\ge
L_{\min}(\boldsymbol{\theta}^{(r)},
\boldsymbol V_{ct}^{(r)}).
\end{equation}
Combining the above inequalities
yields~\eqref{eq:pinc_feasibility_preservation}.
\end{proof}

\subsection{Nested Bisection for Reference Trajectory Optimization}
\label{sec:pinc_nested_bisection}

For a fixed schedule $\boldsymbol{\theta}^{(r)}$ and
partition, problem~\eqref{eq:pinc_update_problem}
reduces to finding, for each contingency $c$ and
interval $t$, the largest power deficit $L$ such that
\begin{equation}
\mathcal F(L)=\{\boldsymbol V\in\mathcal V:
L_k(\boldsymbol V)\ge L,\ k=0,\ldots,N\}\ne\emptyset.
\label{eq:pinc_trial_feasibility}
\end{equation}
Since $\mathcal F(L)$ shrinks monotonically as $L$
increases, the optimal value can be obtained by
bisection provided that feasibility can be
determined exactly.

\begin{proposition}
\label{prop:pinc_feasible_rate}
For $1\le k<N$, fix admissible rates $V_0,\ldots,V_{k-1}$
satisfying $L_i\ge L$ for $i<k$.
Let $\mathcal L_k(v)$ denote the power support
in~\eqref{eq:pinc_support} evaluated at $V_k=v$.
Then
\begin{equation}
\{v\in[\varepsilon_v,V_{k-1}]:\mathcal L_k(v)\ge L\}
=[V_k^{\min},V_{k-1}].
\label{eq:pinc_feasible_rate}
\end{equation}
If $\mathcal L_k(\varepsilon_v)<L$, then $V_k^{\min}$
is the unique root of $\mathcal L_k(v)=L$ on
$[\varepsilon_v,V_{k-1}]$.
\end{proposition}

A lower reference rate allows more time for SGs
to respond but reduces instantaneous inertial support.
Proposition~\ref{prop:pinc_feasible_rate} enables the
inner bisection to identify the lowest reference
rate that maintains sufficient power support at each
partition point.
Starting from $V_0=\rho$, we sequentially select
$V_k=V_k^{\min}$ for $k=1,\ldots,N-1$, taking
$\varepsilon_v$ directly whenever feasible.
Setting $V_N=0$ completes the reference rate vector
$\widehat{\boldsymbol V}(L)$.

\begin{theorem}
\label{thm:pinc_bisection}
For any $L\le L_0=\Phi(0,\rho)$,
$\widehat{\boldsymbol V}(L)$ maximizes $L_N$ among
all reference trajectories satisfying $L_k\ge L$
for $k<N$. Consequently,
\begin{equation}
\mathcal F(L)\ne\emptyset
\iff L_N\big(\widehat{\boldsymbol V}(L)\big)\ge L.
\label{eq:pinc_terminal_test}
\end{equation}
The nested bisection method converges to the global
optimal value of~\eqref{eq:pinc_update_problem}.
\end{theorem}

Since the inertial contribution vanishes at $V_N=0$,
the terminal power support depends on the preceding
reference rates solely through the SG response bounds.
Theorem~\ref{thm:pinc_bisection} thus enables the outer
bisection to determine the feasibility of each trial
power deficit by checking only the terminal power
support of the constructed trajectory.

The outer bisection is initialized with
\begin{equation}
\label{eq:pinc_bisection_bounds}
\begin{aligned}
\underline L&=L_{\min}(\boldsymbol{\theta}^{(r)},
\boldsymbol V_{ct}^{(r)}),\\
\overline L&=\min\Big\{L_0,\Phi(\delta_{\mathrm N},0)
+\sum_{g\in\mathcal G_{ct}}q_g(\xi_{N-1})\Big\}.
\end{aligned}
\end{equation}
At each midpoint $L=(\underline L+\overline L)/2$,
if $L_N(\widehat{\boldsymbol V}(L))\ge L$, update
$\underline L=L$ and retain $\widehat{\boldsymbol V}(L)$.
Otherwise, update $\overline L=L$.
Once $\overline L-\underline L\le\varepsilon_L$,
the reference trajectory associated with $\underline L$
is returned as $\boldsymbol V_{ct}^{(r+1)}$.

The proofs of Proposition~\ref{prop:pinc_feasible_rate}
and Theorem~\ref{thm:pinc_bisection} are provided in the
supplementary material~\cite{AFTEsupp2026}.

\subsection{Iterative Solution Framework}
\label{sec:pinc_iteration}

The proposed iterative solution framework is
summarized in Algorithm~\ref{alg:pinc}.
Let $\mathrm{FCS}(\boldsymbol V)$ denote the solution
of the FCS problem with fixed reference trajectories
$\boldsymbol V$, and let
$C^{(r)}=C(\boldsymbol{\theta}^{(r)})$ denote the
operating cost at iteration $r$. The finite termination of Algorithm~\ref{alg:pinc}
is established by the following proposition.

\begin{algorithm}[!htbp]
\caption{Iterative Solution Framework for the FCS}
\label{alg:pinc}
\begin{algorithmic}[1]
\Require Initial reference trajectories
$\boldsymbol V^{(0)}$
and tolerance $\varepsilon_C$.
\Ensure Scheduling solution $\boldsymbol{\theta}^{*}$.
\State $r\gets0$, $\boldsymbol{\theta}^{(0)}
\gets\mathrm{FCS}(\boldsymbol V^{(0)})$
\Repeat
    \ForAll{contingencies $c$ and intervals $t$}
        \State Obtain $\boldsymbol V_{ct}^{(r+1)}$
        by solving~\eqref{eq:pinc_update_problem}
    \EndFor
    \State Update $\ell_k$ and $\gamma_{gki}$
    using~\eqref{eq:pinc_duration}
    and~\eqref{eq:pinc_weights}
    \State Update the AFTE constraints using~\eqref{eq:pinc_aux}
    and~\eqref{eq:pinc_linear}
    \State $\widehat{\boldsymbol{\theta}}
    \gets\mathrm{FCS}(\boldsymbol V^{(r+1)})$
    \State $\displaystyle
    \boldsymbol{\theta}^{(r+1)}
    \in\arg\min_{\boldsymbol{\theta}\in
    \{\boldsymbol{\theta}^{(r)},
    \widehat{\boldsymbol{\theta}}\}}
    C(\boldsymbol{\theta})$
    \State $r\gets r+1$
\Until{$(C^{(r-1)}-C^{(r)})/C^{(r-1)}
\le\varepsilon_C$}
\State \Return $\boldsymbol{\theta}^{*}
\gets\boldsymbol{\theta}^{(r)}$
\end{algorithmic}
\end{algorithm}

\begin{proposition}
\label{prop:pinc_convergence}
Suppose that the operating cost is bounded below
by $\underline C>0$.
Algorithm~\ref{alg:pinc} generates a nonincreasing
sequence of operating costs satisfying
\begin{equation}
\underline C\le C^{(r+1)}\le C^{(r)}
\label{eq:pinc_cost_monotonicity}
\end{equation}
and terminates in finitely many steps.
\end{proposition}

\begin{proof}
According to Lemma~\ref{lem:pinc_feasibility},
$\boldsymbol{\theta}^{(r)}$ remains feasible
under the updated reference trajectories
$\boldsymbol V^{(r+1)}$.
Since the lower-cost feasible solution is retained
at each iteration, \eqref{eq:pinc_cost_monotonicity}
holds directly.

By the monotone convergence theorem, the sequence
$\{C^{(r)}\}$ converges to a finite limit
$C^*\ge\underline C>0$ if continued indefinitely.
Consequently,
\begin{equation}
\lim_{r\to\infty}
\frac{C^{(r)}-C^{(r+1)}}{C^{(r)}}=0.
\label{eq:pinc_convergence}
\end{equation}
Hence, the termination criterion is satisfied
in finitely many steps for any $\varepsilon_C>0$.
\end{proof}
 
\section{Case Study}
\label{sec:case_study}

\subsection{Test System and Experimental Setup}
\label{sec:case_system}

The case study considers a modified IEEE 39-bus system over
24 hourly intervals. The ten SGs at buses 30--39 have a
combined capacity of 7367~MW. Three 500-MW RES plants,
denoted by RES1, RES2, and RES3, are connected to buses 3,
12, and 25, respectively. Fig.~\ref{fig:case_profiles}
illustrates the hourly profiles of system demand and
aggregate available RES power.
The outage of each SG and RES plant is considered
individually in every hour, yielding a total of 312 candidate
$N-1$ contingencies. 
Table~\ref{tab:case_parameters} summarizes the frequency
response parameters and security limits. 
The hourly load damping coefficient, expressed in MW/Hz,
is set to $D_t=0.3\sum_b P_{bt}^{\mathrm L}/f_0$.

% fig2_profiles.tex. Compile directly for a cropped picture with no caption.
% Preamble for \input in the document body:
%   \usepackage{amsmath,pgfplots}
%   \pgfplotsset{compat=1.18}
% \input{Fig/fig2_profiles.tex} supplies the float, caption and label.
% Inside a figure environment it inserts only the artwork.
\ifdefined\figure
  \ifcsname @captype\endcsname
    \let\AFTEfinishProfiles\relax
  \else
    \begin{figure}[!htbp]
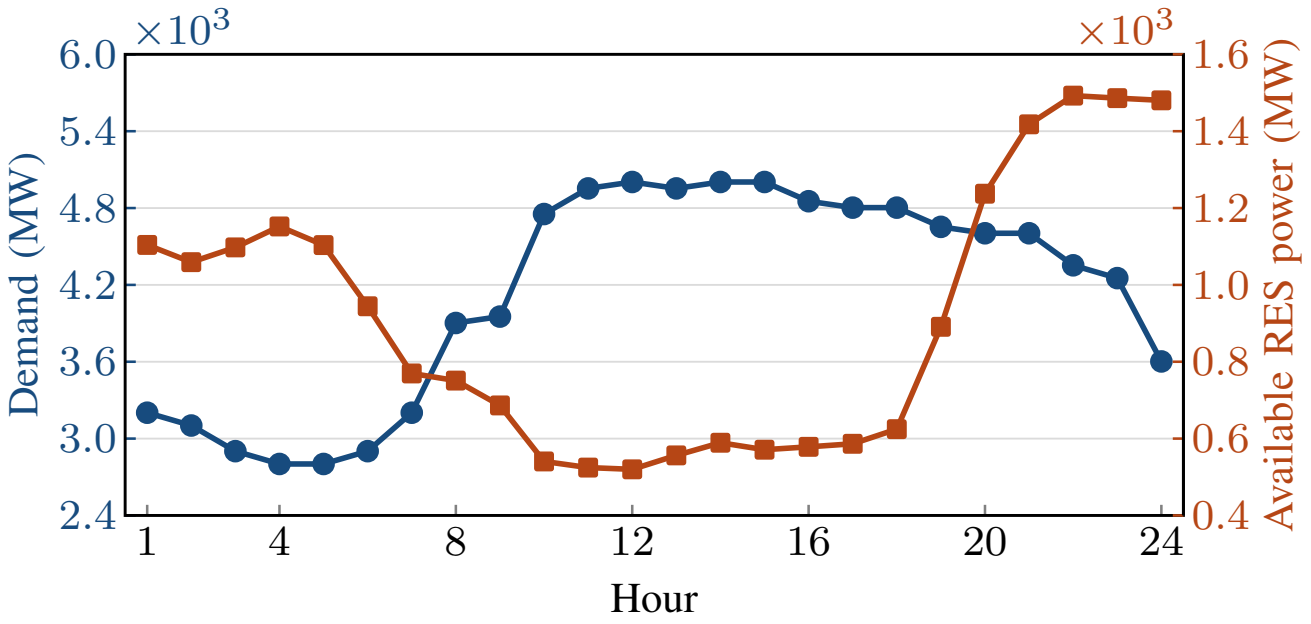

    \centering
    \def\AFTEfinishProfiles{%
      \caption{Hourly demand and available RES power.}
      \label{fig:case_profiles}
      \end{figure}}
  \fi
\else
  \documentclass[10pt,border=2pt]{standalone}
  \usepackage{amsmath,pgfplots}
  \pgfplotsset{compat=1.18}
  \renewcommand{\rmdefault}{ptm}
  \def\AFTEfinishProfiles{\end{minipage}\end{document}}
  \begin{document}
  \begin{minipage}{21pc}
  \centering
\fi
\begingroup
% Base case from input/IEEE39.xlsx, loaded by dynamics.parameters('both').
% Hourly sums over buses and RES plants, before curtailment, in MW.
\definecolor{CSnavy}{HTML}{174B7E}
\definecolor{CSrust}{HTML}{B64615}
\begin{tikzpicture}
\pgfplotsset{CSprofile/.style={
  at={(0,0)},anchor=south west,scale only axis,
  width=70mm,height=30.5mm,xmin=.5,xmax=24.5,
  axis line style={line width=.55pt},tick style={line width=.48pt},
  tick align=inside,major tick length=2pt,scaled x ticks=false,
  scaled y ticks=base 10:-3,tick scale binop=\times,
  tick label style={font=\footnotesize,inner sep=2pt},
  yticklabel style={inner xsep=1.4pt,/pgf/number format/fixed,
    /pgf/number format/fixed zerofill,/pgf/number format/precision=1},
  label style={font=\footnotesize,inner sep=1.5pt},
  every axis plot/.append style={line width=1.05pt,line join=round}}}
\begin{axis}[CSprofile,axis lines=box,xtick pos=bottom,ytick pos=left,
  xtick={1,4,8,12,16,20,24},xlabel={\footnotesize Hour},
  ymin=2400,ymax=6000,ytick={2400,3000,...,6000},
  ylabel={\footnotesize Demand (MW)},ylabel style={text=CSnavy,inner sep=1pt},
  every y tick scale label/.style={at={(axis description cs:0,1)},
    anchor=south west,font=\footnotesize,inner sep=1pt,text=CSnavy},
  yticklabel style={text=CSnavy},y tick style={CSnavy},
  ymajorgrids,grid style={black!14,line width=.35pt}]
\addplot[CSnavy,mark=*,mark size=1.6pt,mark options={fill=CSnavy,draw=none}]
  coordinates {
    (1,3202.165760) (2,3102.098080) (3,2901.962720) (4,2801.895040)
    (5,2801.895040) (6,2901.962720) (7,3202.165760) (8,3902.639520)
    (9,3952.673360) (10,4753.214800) (11,4953.350160) (12,5003.384000)
    (13,4953.350160) (14,5003.384000) (15,5003.384000) (16,4853.282480)
    (17,4803.248640) (18,4803.248640) (19,4653.147120) (20,4603.113280)
    (21,4603.113280) (22,4352.944080) (23,4252.876400) (24,3602.436480)
  };
\end{axis}
\begin{axis}[CSprofile,axis x line=none,axis y line*=right,
  xtick=\empty,ytick pos=right,axis background/.style={fill=none},
  ymin=400,ymax=1600,ytick={400,600,...,1600},
  ylabel={\footnotesize Available RES power (MW)},
  ylabel style={text=CSrust,inner sep=1pt},
  every y tick scale label/.style={at={(axis description cs:1,1)},
    anchor=south east,font=\footnotesize,inner sep=1pt,text=CSrust},
  yticklabel style={text=CSrust},y tick style={CSrust}]
\addplot[CSrust,mark=square*,mark size=1.35pt,
  mark options={fill=CSrust,draw=none}]
  coordinates {
    (1,1104.015550) (2,1059.188044) (3,1097.606965) (4,1152.104381)
    (5,1103.626798) (6,944.399181) (7,769.551655) (8,750.982355)
    (9,686.330835) (10,540.560548) (11,524.577494) (12,520.019554)
    (13,556.310815) (14,589.229014) (15,571.118302) (16,578.565110)
    (17,586.496112) (18,624.603101) (19,890.930676) (20,1237.313190)
    (21,1417.877927) (22,1492.553191) (23,1486.049164) (24,1480.306346)
  };
\end{axis}
\end{tikzpicture}%
\endgroup
\AFTEfinishProfiles

\begin{table}[!htbp]
\centering
\caption{Frequency Response Parameters and Security Limits}
\label{tab:case_parameters}
\footnotesize
\setlength{\tabcolsep}{3pt}
\begin{tabular*}{\columnwidth}{@{\extracolsep{\fill}}lrlr@{}}
\toprule
Parameter & Value or range & Parameter & Value or range \\
\midrule
$f_0$ & 50~Hz & $\rho$ & 1~Hz/s \\
$f_0-\delta_{\mathrm Q}$ & 49.75~Hz & $f_0-\delta_{\mathrm N}$ & 49.50~Hz \\
$d_{\mathrm{SG}}$ & 0.033~Hz & $d_{\mathrm{RES}}$ & 0.050~Hz \\
$H_g$ & 4.8--7.2~s & $F_g$ & 0.28--0.35 \\
$T_{\mathrm{G}g}$ & 0.15--0.30~s & $T_{\mathrm{R}g}$ & 6--10~s \\
$\overline R_g$ & $0.5\overline P_g$ & $\overline P_g/(f_0K_g)$ & 5\% \\
\bottomrule
\end{tabular*}
\end{table}

All experiments were conducted using Python 3.13.5 and
Gurobi 12.0.3 on a PC equipped with an Intel Core
i5-14600KF processor and 32~GB of RAM. For each MILP,
the solver was configured with four threads, a relative
MIP gap tolerance of $10^{-4}$, and a time limit of 1800~s.

\subsection{Illustration of the Adaptive Frequency Trajectory Envelope}
\label{sec:case_example}

To construct the initial frequency trajectory envelope,
we divide the admissible frequency drop interval
$[0,\delta_{\mathrm N}]$ into 16 equal subintervals
and incorporate the two deadband thresholds as
additional partition nodes, yielding $N=18$ segments.
For all contingencies and scheduling intervals,
the nodal rates of frequency decline are initialized
as a linear function of the frequency drop,
\begin{equation}
V_k^{(0)}=\rho\left(1-\frac{\xi_k}{\delta_{\mathrm N}}\right),
\qquad k=0,\ldots,N.
\label{eq:case_initial_speed}
\end{equation}
The parameter $\varepsilon_v$ in~\eqref{eq:pinc_speed_order}
is set to 0.001~Hz/s.

Starting from the initial reference trajectories,
Algorithm~\ref{alg:pinc} converges after five adaptive
updates with $\varepsilon_C=10^{-4}$, requiring a
total of six MILP solves.
As shown in Table~\ref{tab:case_updates}, the total
operating cost decreases monotonically throughout
the iterative process, with a cumulative reduction
of 2.23\%. The first update alone accounts for 82.2\%
of the total cost savings. The cost reduction stems from the adaptive optimization
of the reference rates $\boldsymbol V$.
By balancing instantaneous inertial support and the
time available for SGs to develop their mechanical
power responses, the proposed max--min optimization
increases $L_{\min}$ under fixed scheduling decisions.
The resulting additional security margin reduces the
conservatism of the AFTE, providing greater flexibility
for subsequent scheduling optimization.

\begin{table}[!htbp]
\centering
\caption{Total Operating Cost at Each AFTE Iteration}
\label{tab:case_updates}
\footnotesize
\setlength{\tabcolsep}{2pt}
\begin{tabular*}{\columnwidth}{@{\extracolsep{\fill}}lcccccc@{}}
\toprule
Iteration $r$ & 0 & 1 & 2 & 3 & 4 & 5 \\
\midrule
Cost ($10^5$~\$)
& 5.08778 & 4.99449 & 4.97792
& 4.97527 & 4.97466 & 4.97432 \\
\bottomrule
\end{tabular*}
\end{table}

% Standalone: pdflatex fig_lmin_gain.tex
% In a manuscript load \usepackage{amsmath,pgfplots} and \pgfplotsset{compat=1.18}.
% \input{Fig/fig_lmin_gain} supplies the figure and caption. All data are embedded.
% For each positive-loss outage-hour pair, evaluate V^(r+1) and V^(r) at theta^(r).
% The gap is zero where the incoming trajectory is retained. No trimming.
\ifdefined\figure
  \ifcsname @captype\endcsname
    \let\LSfinish\relax
  \else
    \begin{figure}[!t]
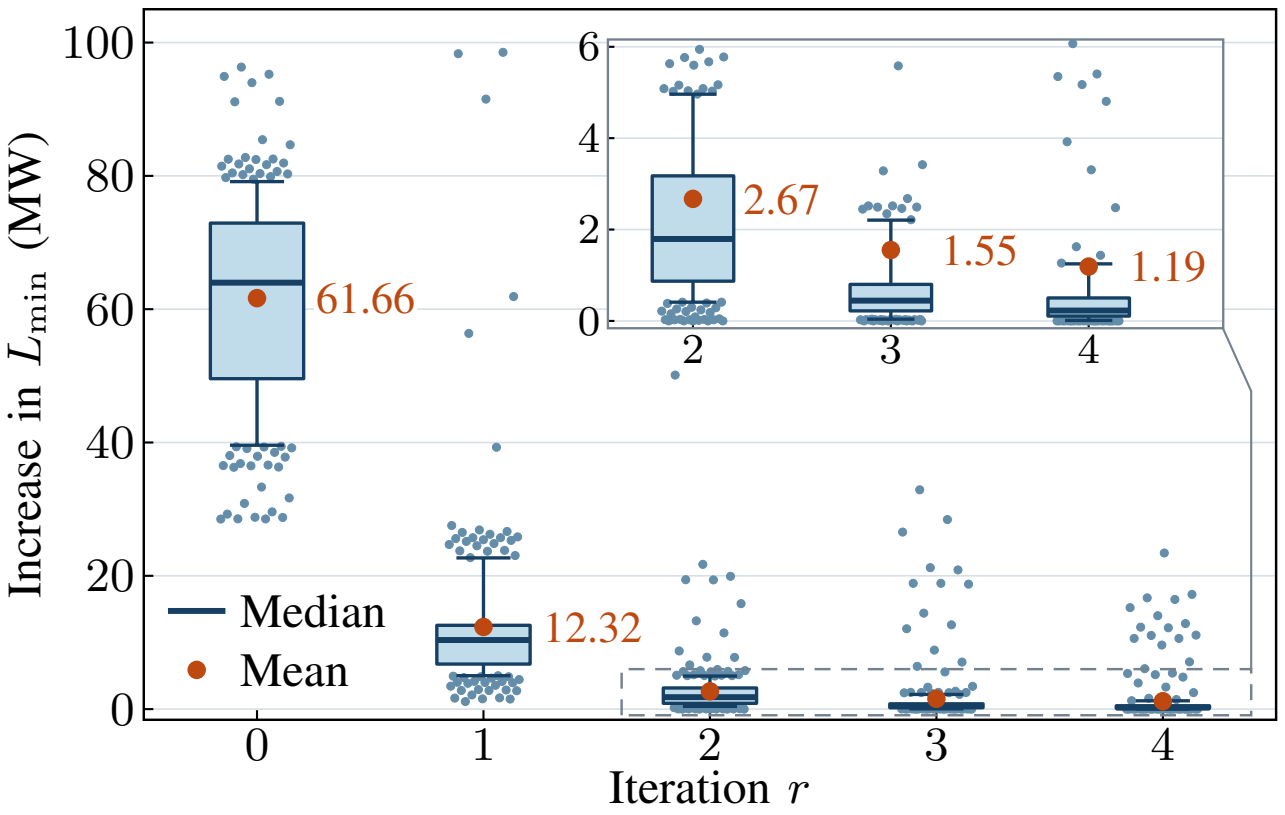

    \centering
    \def\LSfinish{%
      \caption{Increase in $L_{\min}$ after each reference trajectory
      update at fixed $\boldsymbol{\theta}^{(r)}$. }
      \label{fig:lmin_gain}
      \end{figure}}
  \fi
\else
  \documentclass[10pt,border={0pt 1pt 0pt 1pt}]{standalone}
  \usepackage{amsmath,pgfplots}
  \pgfplotsset{compat=1.18}
  \renewcommand{\rmdefault}{ptm}
  \def\LSfinish{\end{minipage}\end{document}}
  \begin{document}
  \begin{minipage}{21pc}
  \centering
\fi
\begingroup
% r=0, n=249, zero-gain events=0, min=28.5154249, max=96.3201712 MW
\def\LSdataA{{39.5884109467}{49.5724105155}{63.9785381615}{72.9141873483}{79.1397353413}{61.6569314049}}
\def\LSmeanA{61.66}
\def\LStailsA{\addplot[LStail] coordinates {(-0.16000,28.515424875) (0.03777,28.534135783) (-0.08446,28.546609723) (0.11331,28.752429718) (-0.00892,28.783614566) (-0.13115,29.258266443) (0.06663,29.593739888) (-0.05560,30.860353307) (0.14217,31.681732191) (0.01994,33.316215318) (-0.10229,36.283154303) (0.09548,36.319826179) (-0.02675,36.503208145) (-0.14898,36.539037757) (0.04879,36.618308191) (-0.07344,36.840395304) (0.12433,37.806954212) (0.00210,37.936117472) (-0.12012,38.044501674) (0.07765,38.523369281) (-0.04458,39.087002236) (0.15319,39.195119987) (0.03096,39.319445650) (-0.09127,39.355411299) (0.10650,39.427198333) (-0.01573,79.499175193) (-0.13796,79.743557619) (0.05981,79.887792655) (-0.06242,80.186729164) (0.13536,80.288622230) (0.01313,80.348154879) (-0.10910,80.442031249) (0.08867,80.661020545) (-0.03356,81.059161869) (-0.15579,81.453076702) (0.04198,81.675432979) (-0.08025,81.783728809) (0.11752,81.926368282) (-0.00471,82.453807423) (-0.12694,82.500346525) (0.07084,82.530391394) (-0.05139,82.763561871) (0.14638,84.664798068) (0.02415,85.430075531) (-0.09808,91.116851490) (0.09969,91.175635233) (-0.02254,93.981472471) (-0.14477,94.920846651) (0.05300,95.247150485) (-0.06923,96.320171172)};}
% r=1, n=252, zero-gain events=0, min=1.1356170, max=98.5350309 MW
\def\LSdataB{{5.0136720495}{6.7581629472}{10.3676935053}{12.5743461740}{22.6856238448}{12.3244468286}}
\def\LSmeanB{12.32}
\def\LStailsB{\addplot[LStail] coordinates {(0.92000,1.135616963) (1.11777,1.514007250) (0.99554,1.542060609) (0.87331,1.655551984) (1.07108,1.690591666) (0.94885,2.127419238) (1.14663,2.760104289) (1.02440,2.790966740) (0.90217,2.801564917) (1.09994,2.870231517) (0.97771,2.935205724) (0.85548,3.444250264) (1.05325,3.573426928) (0.93102,3.873638620) (1.12879,3.956741996) (1.00656,3.993875889) (0.88433,4.031003514) (1.08210,4.153644976) (0.95988,4.170166445) (1.15765,4.434866654) (1.03542,4.645598265) (0.91319,4.730992813) (1.11096,4.855858261) (0.98873,4.863617223) (0.86650,4.940299440) (1.06427,5.010683696) (0.94204,22.728149801) (1.13981,23.040878205) (1.01758,23.683413168) (0.89536,23.747427175) (1.09313,23.820746388) (0.97090,24.505342574) (0.84867,24.696521472) (1.04644,24.844073027) (0.92421,25.159162000) (1.12198,25.313978966) (0.99975,25.410184840) (0.87752,25.589486407) (1.07529,25.716189594) (0.95306,25.717937436) (1.15084,25.839825287) (1.02861,26.232192332) (0.90638,26.510915770) (1.10415,26.650033862) (0.98192,26.882088760) (0.85969,27.543497481) (1.05746,39.287856114) (0.93523,56.365592329) (1.13300,61.894041751) (1.01077,91.515768033) (0.88854,98.329095097) (1.08631,98.535030877)};}
% r=2, n=252, zero-gain events=5, min=0.0000000, max=50.1139361 MW
\def\LSdataC{{0.4102598576}{0.8697748597}{1.7934556916}{3.1750577210}{4.9622734486}{2.6712762584}}
\def\LSmeanC{2.67}
\def\LStailsC{\addplot[LStail] coordinates {(2.00000,0.000000000) (1.87777,0.000000000) (2.07554,0.000000000) (1.95331,0.000000000) (2.15108,0.000000000) (2.02885,0.013554497) (1.90663,0.024927391) (2.10440,0.024986516) (1.98217,0.025201284) (1.85994,0.027551550) (2.05771,0.031824041) (1.93548,0.033674955) (2.13325,0.045792371) (2.01102,0.087774049) (1.88879,0.155483469) (2.08656,0.184242555) (1.96433,0.207044158) (1.84210,0.214781617) (2.03988,0.241581495) (1.91765,0.262822536) (2.11542,0.288509220) (1.99319,0.297550293) (1.87096,0.383193672) (2.06873,0.392330300) (1.94650,0.409265762) (2.14427,0.410090016) (2.02204,4.964832651) (1.89981,5.023897632) (2.09758,5.030256781) (1.97536,5.037558644) (1.85313,5.084175376) (2.05090,5.084422247) (1.92867,5.160441378) (2.12644,5.168227727) (2.00421,5.597843785) (1.88198,5.630634544) (2.07975,5.670633023) (1.95752,5.765395490) (2.15529,5.777159144) (2.03306,5.943772816) (1.91084,6.630456602) (2.10861,7.763676826) (1.98638,7.790894820) (1.86415,8.725486550) (2.06192,11.433434039) (1.93969,13.243039162) (2.13746,15.826445197) (2.01523,19.389297351) (1.89300,19.417982359) (2.09077,19.922808086) (1.96854,21.717547574) (1.84631,50.113936119)};}
% r=3, n=252, zero-gain events=8, min=0.0000000, max=32.9036621 MW
\def\LSdataD{{0.0384582644}{0.2197652254}{0.4440500171}{0.7998265055}{2.2059563404}{1.5515946648}}
\def\LSmeanD{1.55}
\def\LStailsD{\addplot[LStail] coordinates {(3.08000,0.000000000) (2.95777,0.000000000) (3.15554,0.000000000) (3.03331,0.000000000) (2.91108,0.000000000) (3.10885,0.000000000) (2.98663,0.000000000) (2.86440,0.000000000) (3.06217,0.013027624) (2.93994,0.013502714) (3.13771,0.015884394) (3.01548,0.019397010) (2.89325,0.020427374) (3.09102,0.020808028) (2.96879,0.021254654) (2.84656,0.024902546) (3.04433,0.026005041) (2.92210,0.026306215) (3.11988,0.027251744) (2.99765,0.027962007) (2.87542,0.028723441) (3.07319,0.028974329) (2.95096,0.031212042) (3.14873,0.032221317) (3.02650,0.035843387) (2.90427,0.038424240) (3.10204,2.214841544) (2.97981,2.344961777) (2.85758,2.446982968) (3.05536,2.462718949) (2.93313,2.490857659) (3.13090,2.492582013) (3.00867,2.517419683) (2.88644,2.517593910) (3.08421,2.678673258) (2.96198,3.283874542) (3.15975,3.419266489) (3.03752,5.582789066) (2.91529,6.419097277) (3.11306,7.059855314) (2.99084,8.855647392) (2.86861,12.058733171) (3.06638,12.649883023) (2.94415,14.398777490) (3.14192,18.749397470) (3.01969,18.872408163) (2.89746,18.874513371) (3.09523,20.879405915) (2.97300,21.222650876) (2.85077,26.562333012) (3.04854,28.435434006) (2.92631,32.903662148)};}
% r=4, n=252, zero-gain events=25, min=0.0000000, max=23.4247833 MW
\def\LSdataE{{0.0109722743}{0.1063743853}{0.2271618209}{0.5029509298}{1.2490692516}{1.1893208896}}
\def\LSmeanE{1.19}
\def\LStailsE{\addplot[LStail] coordinates {(3.84000,0.000000000) (4.03777,0.000000000) (3.91554,0.000000000) (4.11331,0.000000000) (3.99108,0.000000000) (3.86885,0.000000000) (4.06663,0.000000000) (3.94440,0.000000000) (4.14217,0.000000000) (4.01994,0.000000000) (3.89771,0.000000000) (4.09548,0.000000000) (3.97325,0.000000000) (3.85102,0.000000000) (4.04879,0.000000000) (3.92656,0.000000000) (4.12433,0.000000000) (4.00210,0.000000000) (3.87988,0.000000000) (4.07765,0.000000000) (3.95542,0.000000000) (4.15319,0.000000000) (4.03096,0.000000000) (3.90873,0.000000000) (4.10650,0.000000000) (3.98427,0.010968911) (3.86204,1.266238196) (4.05981,1.436674613) (3.93758,1.623925934) (4.13536,2.478465390) (4.01313,3.307518916) (3.89090,3.921166360) (4.08867,4.805561821) (3.96644,5.172396870) (3.84421,5.348786726) (4.04198,5.404574938) (3.91975,6.068588768) (4.11752,7.088973091) (3.99529,9.610822022) (3.87306,10.606137377) (4.07084,10.607453929) (3.94861,11.048897120) (4.14638,11.106065165) (4.02415,12.201982550) (3.90192,12.297936406) (4.09969,12.837978859) (3.97746,14.011448920) (3.85523,15.229689564) (4.05300,16.455854431) (3.93077,16.693330647) (4.12854,17.212183583) (4.00631,23.424783334)};}
\definecolor{LSink}{HTML}{163F64}
\definecolor{LSbox}{HTML}{C0DBEA}
\definecolor{LSrust}{HTML}{BD4911}
\definecolor{LSdots}{HTML}{648DAA}
\definecolor{LSfine}{HTML}{74818E}
\definecolor{LSgrid}{HTML}{D7DFE6}
\def\LSfont{\fontsize{9}{10.4}\selectfont}
\def\LSsmall{\fontsize{8.3}{9.5}\selectfont}
\pgfplotsset{
 LSbase/.style={anchor=south west,scale only axis,axis lines=box,
    axis line style={line width=.46pt},
    tick pos=left,tick align=inside,major tick length=1.8pt,
    tick style={black,line width=.4pt},scaled ticks=false,
    tick label style={font=\LSfont,inner sep=1.5pt},
    label style={font=\LSfont,inner sep=1pt},
    clip mode=individual,
    ymajorgrids,grid style={LSgrid,line width=.3pt}},
 LStail/.style={only marks,mark=*,mark size=.76pt,color=LSdots,
    mark options={draw=LSdots,fill=LSdots,line width=.01pt}}}
\tikzset{LSrim/.style={draw=LSink,line width=.63pt,line join=round},
         LSmid/.style={draw=LSink,line width=1.12pt},
         LSguide/.style={draw=LSfine,densely dashed,line width=.46pt}}
% Argument order: P10, P25, median, P75, P90, mean, group, box half-width.
\def\LSboxplot#1#2#3#4#5#6#7#8{%
  \draw[LSrim] (axis cs:#7,#1)--(axis cs:#7,#2)
               (axis cs:#7,#4)--(axis cs:#7,#5)
       (axis cs:{#7-.58*#8},#1)--(axis cs:{#7+.58*#8},#1)
       (axis cs:{#7-.58*#8},#5)--(axis cs:{#7+.58*#8},#5);
  \draw[LSrim,fill=LSbox] (axis cs:{#7-#8},#2) rectangle (axis cs:{#7+#8},#4);
  \draw[LSmid] (axis cs:{#7-#8},#3)--(axis cs:{#7+#8},#3);
  \fill[LSrust] (axis cs:#7,#6) circle[radius=1.74pt];}
\def\LSlater{%
  \LStailsC\LStailsD\LStailsE
  \expandafter\LSboxplot\LSdataC{2}{.206}%
  \expandafter\LSboxplot\LSdataD{3}{.206}%
  \expandafter\LSboxplot\LSdataE{4}{.206}}
\def\LSmt#1#2#3{%
  \node[inner sep=.34pt,fill=white,font=\LSsmall,anchor=west,text=LSrust]
    at (axis cs:#1,#2) {#3};}
\begin{tikzpicture}
\begin{axis}[LSbase,width=74.9mm,height=47mm,at={(0,0)},
  xmin=-.5,xmax=4.5,ymin=-1.6,ymax=105,xtick={0,1,2,3,4},ytick={0,20,...,100},
  ylabel={Increase in $L_{\min}$ (MW)},xlabel={Iteration $r$},
  xlabel style={yshift=.6pt},ylabel style={yshift=-.15mm}]
  \LStailsA\LStailsB
  \expandafter\LSboxplot\LSdataA{0}{.206}%
  \expandafter\LSboxplot\LSdataB{1}{.206}%
  \LSlater
  \LSmt{.248}{61.657}{\LSmeanA}
  \LSmt{1.25}{12.324}{\LSmeanB}
  \draw[LSguide] (axis cs:1.61,-.92) rectangle (axis cs:4.39,6);
  \draw[LSfine,line width=.4pt] (axis cs:4.39,6) -- (axis cs:4.39,47.7)
     -- (axis cs:4.265,57.14);
\end{axis}
\begin{axis}[LSbase,width=40.7mm,height=19.1mm,at={(30.7mm,25.9mm)},
    axis background/.style={fill=white},axis line style={draw=LSfine,line width=.44pt},
    major tick length=1.22pt,tick label style={font=\LSsmall,inner sep=1.23pt},
    xmin=1.57,xmax=4.68,xtick={2,3,4},ymin=-.16,ymax=6.16,ytick={0,2,4,6}]
  \LSlater
  \LSmt{2.24}{2.671276}{\LSmeanC}
  \LSmt{3.24}{1.551595}{\LSmeanD}
  \LSmt{4.19}{1.189321}{\LSmeanE}
\end{axis}
\draw[LSmid] (1.6mm,7.2mm)--(5.4mm,7.2mm);
\fill[LSrust] (3.5mm,3.3mm) circle[radius=1.74pt];
\node[font=\LSfont,inner sep=0pt,anchor=west] at (6.3mm,7.2mm) {Median};
\node[font=\LSfont,inner sep=0pt,anchor=west] at (6.3mm,3.3mm) {Mean};
\end{tikzpicture}%
\endgroup
\LSfinish

Fig.~\ref{fig:lmin_gain} illustrates the distribution
of the increase in $L_{\min}$ across contingencies
and scheduling intervals after each reference
trajectory update.
The average increase reaches 61.66~MW at $r=0$,
decreases to 12.32~MW at $r=1$, and gradually
diminishes to 1.19~MW at $r=4$.
This trend is consistent with the diminishing cost
savings observed in Table~\ref{tab:case_updates}.

% Standalone or \input{Fig/fig3_afte.tex} with amsmath and pgfplots (compat=1.18).
% Source data and per-schedule replays are in case_paper/results/figures/.
\ifdefined\figure
  \ifcsname @captype\endcsname
    \let\AFTEfinishEnvelope\relax
  \else
    \begin{figure}[!t]
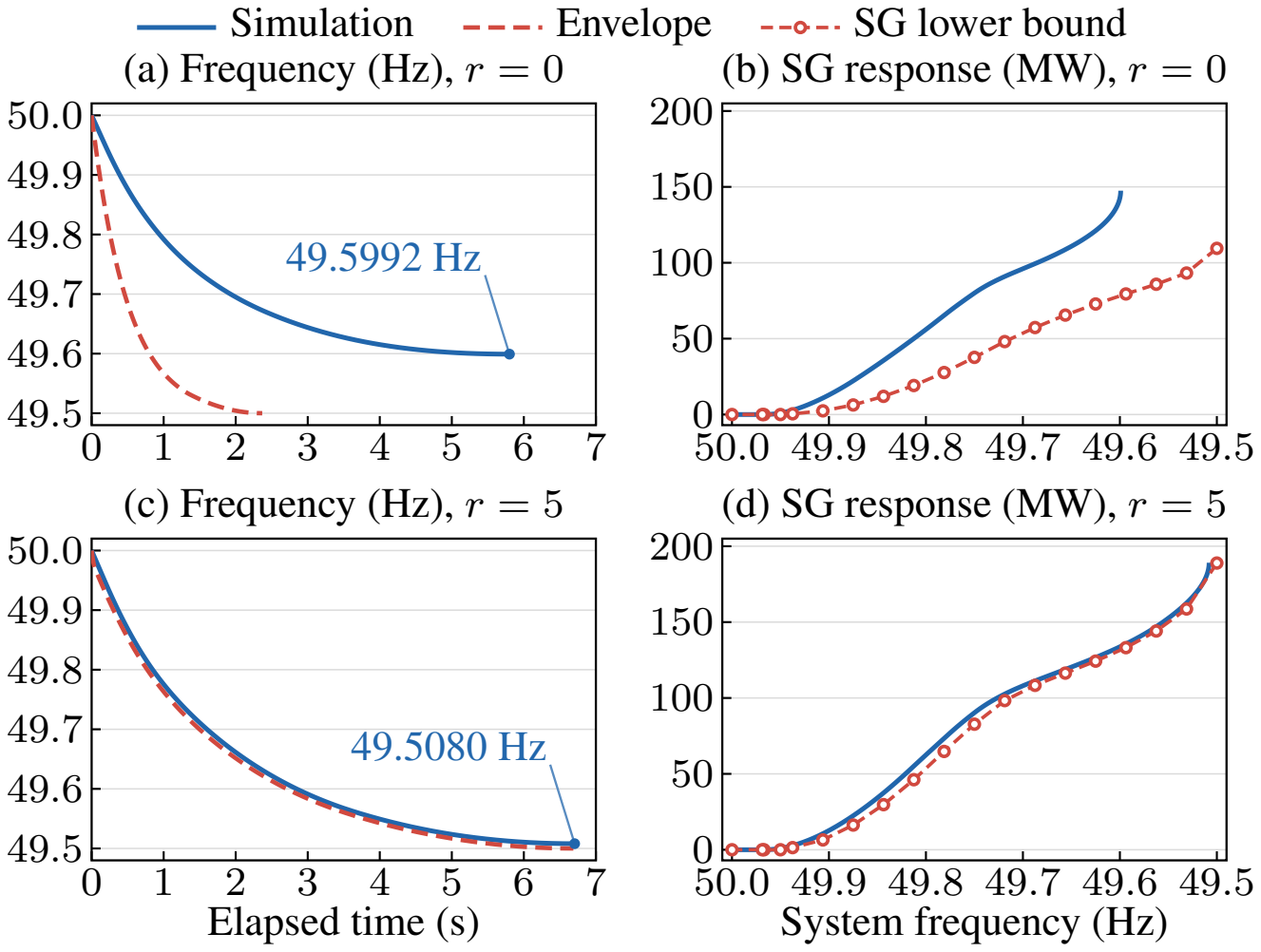

    \centering
    \def\AFTEfinishEnvelope{%
      \caption{Loss of \CSExample{} under the initial (top) and final
      (bottom) schedules.}
      \label{fig:case_envelope}
      \end{figure}}
  \fi
\else
  \documentclass[10pt,border={0pt 1pt 0pt 1pt}]{standalone}
  \usepackage{amsmath,pgfplots}
  \pgfplotsset{compat=1.18}
  \renewcommand{\rmdefault}{ptm}
  \def\AFTEfinishEnvelope{\end{minipage}\end{document}}
  \begin{document}
  \begin{minipage}{21pc}
  \centering
\fi
\def\CSExample{G1 in hour~22}
\def\CSLastRound{5}
\def\CSEndTime{7}
\def\CSMaxPower{205}
\def\CSInitNadir{49.5992}
\def\CSLastNadir{49.5080}
\def\CSInitTime{5.80014}
\def\CSLastTime{6.70492}
\begingroup
\definecolor{CSnavy}{HTML}{2166AC}
\definecolor{CSrust}{HTML}{D1493F}
\def\CSfont{\fontsize{8.3}{9.2}\selectfont}
\pgfplotsset{
  CSpair/.style={width=35.1mm,height=22.4mm,scale only axis,
    anchor=south west,axis lines=box,axis line style={line width=.43pt},
    tick pos=left,tick align=inside,major tick length=1.8pt,
    tick style={black,line width=.4pt},
    tick label style={font=\CSfont,inner sep=1.5pt},
    title style={font=\CSfont,inner sep=.55pt,yshift=-4.2pt},
    xlabel style={font=\CSfont,inner sep=.7pt,yshift=.15pt},
    ymajorgrids,grid style={black!14,line width=.28pt},
    scaled ticks=false,xticklabel style={/pgf/number format/fixed},
    yticklabel style={/pgf/number format/fixed,/pgf/number format/precision=2},
    every axis plot/.append style={line join=round}},
  CSfreq/.style={CSpair,xmin=0,xmax=\CSEndTime,xtick={0,1,...,\CSEndTime},
    ymin=49.48,ymax=50.02,ytick={49.5,49.6,...,50},
    yticklabel style={/pgf/number format/.cd,fixed,fixed zerofill,precision=1}},
  CSmechanical/.style={CSpair,x dir=reverse,xmin=49.49,xmax=50.01,
    xtick={49.5,49.6,...,50},
    xticklabel style={/pgf/number format/.cd,fixed,fixed zerofill,precision=1},
    ymin=-7,ymax=\CSMaxPower,ytick={0,50,...,\CSMaxPower}}
}
\tikzset{
  CSsim/.style={CSnavy,line width=.94pt},
  CSref/.style={CSrust,line width=.87pt,dash pattern=on 3.3pt off 1.65pt},
  CSsg/.style={CSrust,line width=.69pt,dash pattern=on 2.4pt off 1.25pt}
}
\def\CSminnote#1#2{%
  \draw[CSnavy!75,line width=.44pt] (axis cs:#1,#2) -- ++(-1.7mm,5.5mm)
     node[anchor=south east,inner sep=.45pt,font=\CSfont,text=CSnavy] {#2~Hz};
  \fill[CSnavy] (axis cs:#1,#2) circle[radius=1.07pt];}
% Curves from the saved schedules, generated by case_paper/illustrate.py.
\def\CSInitPower#1{\addplot[#1] coordinates {
(49.5,109.484128) (49.53125,93.2285243) (49.5625,85.8383747) (49.59375,79.4471049) (49.625,72.8247824)
(49.65625,65.5238748) (49.6875,57.3163847) (49.71875,48.0611022) (49.75,37.6586128) (49.78125,27.6685213)
(49.8125,19.1162954) (49.84375,11.9788767) (49.875,6.3017102) (49.90625,2.42802282) (49.9375,0.463565034)
(49.95,0) (49.967,0) (49.96875,0) (50,0)
};}
\def\CSInitFreq#1{\addplot[#1] coordinates {
(0,50) (0.00967741935,49.9904133) (0.0193548387,49.9810081) (0.0385775133,49.9628625) (0.0583007382,49.9449577)
(0.0782329239,49.9275649) (0.0982329239,49.9107899) (0.118988479,49.8940805) (0.139388479,49.8783151) (0.160310219,49.8628049)
(0.181614566,49.8476588) (0.203457216,49.8327911) (0.225361978,49.8185119) (0.247517367,49.8047) (0.270148946,49.7911988)
(0.292811485,49.7782869) (0.316340896,49.7654781) (0.339870308,49.7532575) (0.364340896,49.7411519) (0.389007563,49.72952)
(0.413007563,49.71875) (0.439161409,49.7075856) (0.464546024,49.697281) (0.48993064,49.6875) (0.517203367,49.6775284)
(0.544476094,49.6680682) (0.571748822,49.6591193) (0.59972862,49.6504476) (0.62972862,49.6416444) (0.658617509,49.6336458)
(0.686395286,49.6263976) (0.717665128,49.6187161) (0.749093699,49.6114286) (0.78052227,49.6045732) (0.809093699,49.5987161)
(0.836807985,49.5933756) (0.870807985,49.5872025) (0.902807985,49.5817225) (0.934807985,49.5765625) (0.966807985,49.5717225)
(0.998807985,49.5672025) (1.03080798,49.5630025) (1.07147465,49.5580427) (1.11147465,49.5534677) (1.15147465,49.5491927)
(1.19147465,49.5452177) (1.23147465,49.5415427) (1.27147465,49.5381677) (1.31147465,49.5350927) (1.35147465,49.5323177)
(1.40814132,49.5288) (1.47814132,49.5247531) (1.54814132,49.5210125) (1.60814132,49.51805) (1.66814132,49.5153125)
(1.72814132,49.5128) (1.78814132,49.5105125) (1.85814132,49.5081281) (1.91814132,49.5063281) (1.98814132,49.5045125)
(2.05814132,49.5030031) (2.11814132,49.5019531) (2.17814132,49.5011281) (2.23814132,49.5005281) (2.29814132,49.5001531)
(2.36814132,49.5)
};}
\def\CSLastPower#1{\addplot[#1] coordinates {
(49.5,188.904696) (49.53125,158.6613) (49.5625,144.133759) (49.59375,133.163283) (49.625,124.28851)
(49.65625,116.369725) (49.6875,108.326804) (49.71875,98.2888553) (49.75,82.7321444) (49.78125,64.7758243)
(49.8125,46.1521498) (49.84375,29.7214878) (49.875,16.276129) (49.90625,6.48558476) (49.9375,1.40253886)
(49.95,0) (49.967,0) (49.96875,0) (50,0)
};}
\def\CSLastFreq#1{\addplot[#1] coordinates {
(0,50) (0.00536965703,49.9948429) (0.0112274647,49.9897017) (0.0170852724,49.9850664) (0.02294308,49.980937)
(0.028312737,49.9775962) (0.0341705447,49.9744363) (0.0400283524,49.9717824) (0.04588616,49.9696343) (0.131999633,49.9454652)
(0.191637464,49.9291732) (0.257811108,49.9117202) (0.322416397,49.8953276) (0.355555072,49.8871819) (0.389968311,49.8789126)
(0.424738297,49.8707542) (0.458339492,49.8630596) (0.491940688,49.8555519) (0.525541884,49.8482308) (0.559100036,49.8411051)
(0.593632898,49.8339616) (0.626596085,49.8273205) (0.661128947,49.8205495) (0.695661809,49.813969) (0.73045016,49.8075252)
(0.766370124,49.8010499) (0.802290088,49.7947549) (0.838210052,49.78864) (0.874130016,49.7827055) (0.945466163,49.7713902)
(1.01821501,49.7604123) (1.08888532,49.7502896) (1.16846789,49.7394617) (1.24354993,49.7297359) (1.32105396,49.720195)
(1.40942162,49.7098579) (1.4969767,49.7000631) (1.58735614,49.6904174) (1.68135448,49.6808593) (1.77669889,49.6715773)
(1.87533103,49.6624074) (1.97552967,49.6535384) (2.07678713,49.6449799) (2.1819391,49.6365036) (2.28319655,49.6287374)
(2.39140904,49.620858) (2.49697927,49.6135419) (2.6025495,49.6065852) (2.71291838,49.5996966) (2.82007913,49.5933839)
(2.94147334,49.5866336) (3.05647838,49.5805993) (3.17148341,49.5749158) (3.28009928,49.5698703) (3.39510432,49.564869)
(3.52668082,49.5595444) (3.66556952,49.5542161) (3.80445823,49.5491665) (3.94334693,49.5443954) (4.09149489,49.5396133)
(4.23038359,49.535418) (4.37853154,49.53125) (4.54018487,49.5270281) (4.67874486,49.5236531) (4.84039819,49.52)
(4.97895818,49.5171125) (5.14061151,49.5140281) (5.30226484,49.51125) (5.46391816,49.5087781) (5.60247816,49.5069031)
(5.76413148,49.505) (5.92578481,49.5034031) (6.0643448,49.5022781) (6.22599813,49.50125) (6.38765145,49.5005281)
(6.52621145,49.5001531) (6.68786477,49.5)
};}
\def\CSInitSimFreq#1{\addplot[#1] coordinates {
(0,50) (0.195,49.948013) (0.225,49.9401667) (0.255,49.9324918) (0.275,49.9274713)
(0.3,49.9213043) (0.32,49.9164574) (0.345,49.9105067) (0.365,49.905832) (0.39,49.9000955)
(0.41,49.8955911) (0.435,49.8900657) (0.46,49.8846562) (0.485,49.8793611) (0.51,49.8741793)
(0.535,49.8691092) (0.56,49.8641494) (0.585,49.8592977) (0.61,49.8545521) (0.635,49.8499108)
(0.66,49.8453718) (0.685,49.840933) (0.71,49.8365926) (0.74,49.8315056) (0.765,49.8273547)
(0.795,49.822477) (0.825,49.8177098) (0.855,49.813051) (0.885,49.8084985) (0.915,49.8040503)
(0.945,49.7997042) (0.975,49.7954584) (1.005,49.7913107) (1.035,49.7872594) (1.065,49.7833025)
(1.1,49.7788029) (1.13,49.7750434) (1.16,49.7713709) (1.19,49.7677825) (1.225,49.7636991)
(1.255,49.7602847) (1.29,49.7563981) (1.325,49.7526129) (1.36,49.7489259) (1.395,49.7453335)
(1.43,49.7418314) (1.465,49.7384154) (1.505,49.7346122) (1.54,49.7313688) (1.58,49.7277547)
(1.615,49.7246703) (1.655,49.7212313) (1.73,49.7150197) (1.77,49.7118276) (1.81,49.7087161)
(1.89,49.7027262) (1.93,49.6998434) (1.975,49.6966865) (2.06,49.6909639) (2.105,49.6880571)
(2.15,49.6852326) (2.24,49.6798218) (2.285,49.6772317) (2.335,49.674441) (2.385,49.6717397)
(2.435,49.6691208) (2.54,49.663836) (2.645,49.6588302) (2.755,49.653874) (2.865,49.6492016)
(2.975,49.6448021) (3.085,49.6406654) (3.2,49.6366111) (3.315,49.6328225) (3.43,49.6292893)
(3.545,49.6260015) (3.665,49.6228221) (3.785,49.6198889) (3.905,49.6171919) (4.025,49.6147211)
(4.15,49.612378) (4.275,49.6102601) (4.405,49.6082857) (4.535,49.6065336) (4.665,49.6049934)
(4.8,49.6036079) (4.935,49.6024298) (5.07,49.6014491) (5.21,49.60063) (5.355,49.5999833)
(5.5,49.5995309) (5.65,49.5992561) (5.8,49.5991668)
};}
\def\CSInitSimPower#1{\addplot[#1] coordinates {
(49.5991668249,147.489341) (49.5991669277,147.436976) (49.5991672251,147.384583) (49.5991677175,147.33216) (49.5991692889,147.227227)
(49.599173118,147.069608) (49.5991766568,146.964383) (49.5991889772,146.700805) (49.5992062992,146.436493) (49.599228672,146.171444)
(49.5992561456,145.905655) (49.5993186122,145.425367) (49.5994079531,144.888882) (49.5995066288,144.403484) (49.5996369513,143.861291)
(49.5997731948,143.370729) (49.5999460311,142.822767) (49.600121242,142.326985) (49.6003154119,141.82871) (49.6005288689,141.327931)
(49.6007890689,140.768557) (49.6010443417,140.262448) (49.6016162489,139.242584) (49.602272314,138.212439) (49.6030154178,137.171907)
(49.6038485229,136.120882) (49.6047207289,135.118517) (49.6056785677,134.106605) (49.6067247469,133.085054) (49.6078620462,132.05377)
(49.609018238,131.074174) (49.6102601132,130.08579) (49.6115901734,129.088536) (49.6130109829,128.082329) (49.6145251701,127.067083)
(49.6161354291,126.042708) (49.6177347545,125.073985) (49.6195390725,124.03166) (49.6213253652,123.045937) (49.6232058446,122.051856)
(49.625183014,121.049326) (49.6294377337,119.018503) (49.63394803,117.021968) (49.6386925655,115.062088) (49.6417681169,113.85618)
(49.6448020984,112.709764) (49.6481780829,111.47907) (49.6515030104,110.30833) (49.6585985842,107.927678) (49.6663171197,105.487294)
(49.673893664,103.211683) (49.6815908018,101.020721) (49.6896617059,98.8191698) (49.7106514572,93.2188474) (49.7166467777,91.5588051)
(49.7216563139,90.1167801) (49.7277546598,88.2666554) (49.7332127042,86.4950724) (49.7379342502,84.8513926) (49.7428230791,83.0178047)
(49.7463505173,81.5978283) (49.7499694324,80.0447483) (49.7591637055,75.9172802) (49.7671924,72.2081041) (49.7713708625,70.2252624)
(49.7756639045,68.1428693) (49.7933723753,59.2933505) (49.8004215536,55.8428832) (49.8077499669,52.3077967) (49.8161449027,48.3184005)
(49.8249018928,44.2201984) (49.8340342473,40.0101294) (49.8418128104,36.4807851) (49.8499108309,32.8765749) (49.8573868311,29.6127829)
(49.8651326273,26.296156) (49.8731563659,22.9355284) (49.8783157287,20.8495659) (49.8835880297,18.7936853) (49.8889746055,16.7746731)
(49.894476711,14.8000683) (49.900095507,12.8782416) (49.9046752719,11.3849901) (49.910506679,9.58225454) (49.9152576751,8.19811369)
(49.9213043261,6.55081666) (49.9262282957,5.30769283) (49.9312294684,4.14540855) (49.93503094,3.34818966) (49.9401667012,2.39638345)
(49.944068578,1.77289446) (49.948013048,1.23326491) (49.9519952653,0.783622184) (49.9559863073,0.42992096) (49.9599808478,0.177918477)
(49.9639779889,0.0336950755) (49.9679767815,0) (50,0)
};}
\def\CSLastSimFreq#1{\addplot[#1] coordinates {
(0,50) (0.135,49.962126) (0.195,49.9453635) (0.24,49.9330598) (0.28,49.9223942)
(0.31,49.9145674) (0.335,49.9081599) (0.365,49.9006104) (0.39,49.8944362) (0.415,49.888369)
(0.44,49.882409) (0.465,49.8765563) (0.495,49.8696745) (0.52,49.8640572) (0.55,49.8574567)
(0.58,49.8510084) (0.61,49.8447109) (0.635,49.8395773) (0.665,49.8335528) (0.695,49.8276746)
(0.725,49.8219411) (0.755,49.8163502) (0.785,49.8108994) (0.815,49.8055851) (0.845,49.8004036)
(0.875,49.7953514) (0.905,49.7904249) (0.935,49.7856209) (0.965,49.7809263) (1,49.7755747)
(1.035,49.7703546) (1.07,49.7652603) (1.11,49.7595854) (1.145,49.7547433) (1.185,49.7493447)
(1.22,49.7447341) (1.26,49.739586) (1.3,49.7345592) (1.34,49.7296463) (1.38,49.7248411)
(1.425,49.7195573) (1.47,49.7143962) (1.515,49.7093521) (1.56,49.7044198) (1.605,49.6995951)
(1.65,49.6948741) (1.695,49.6902534) (1.74,49.6857298) (1.79,49.6808143) (1.835,49.6764873)
(1.885,49.6717843) (1.935,49.667189) (1.985,49.6626988) (2.035,49.6583113) (2.085,49.6540242)
(2.135,49.6498354) (2.185,49.6457431) (2.235,49.6417452) (2.285,49.6378399) (2.335,49.6340257)
(2.39,49.629933) (2.44,49.6263044) (2.495,49.6224122) (2.545,49.6189623) (2.6,49.6152632)
(2.65,49.6119857) (2.705,49.6084726) (2.76,49.6050544) (2.815,49.6017293) (2.87,49.5984955)
(2.925,49.5953514) (2.98,49.5922952) (3.035,49.5893254) (3.09,49.5864404) (3.15,49.5833879)
(3.205,49.580675) (3.265,49.5778066) (3.32,49.5752593) (3.38,49.5725681) (3.435,49.5701799)
(3.495,49.567659) (3.61,49.5630667) (3.735,49.5584) (3.875,49.5534592) (4.015,49.5488026)
(4.155,49.5444252) (4.3,49.5401804) (4.44,49.5363558) (4.585,49.532673) (4.73,49.5292681)
(4.875,49.5261359) (5.02,49.5232713) (5.17,49.5205841) (5.32,49.5181724) (5.47,49.5160306)
(5.62,49.5141535) (5.775,49.5124863) (5.925,49.5111313) (6.08,49.5099929) (6.235,49.5091149)
(6.39,49.5084921) (6.545,49.5081191) (6.705,49.5079907)
};}
\def\CSLastSimPower#1{\addplot[#1] coordinates {
(49.507990734,189.114304) (49.5079908546,189.057095) (49.5079912246,188.999853) (49.5079918441,188.942579) (49.5079952012,188.770564)
(49.50800081,188.598257) (49.5080058023,188.483223) (49.5080226791,188.19507) (49.5080458528,187.906103) (49.5080820034,187.558264)
(49.5081191057,187.267498) (49.5082124286,186.683496) (49.5083446987,186.037274) (49.5084920555,185.446308) (49.5086654131,184.851995)
(49.5088649475,184.254318) (49.5091148805,183.592963) (49.509369963,182.988156) (49.5096517741,182.379925) (49.5099604937,181.768249)
(49.5103313811,181.091404) (49.5106972001,180.472431) (49.511511444,179.223947) (49.5124862965,177.897772) (49.513530476,176.620037)
(49.5146891226,175.327784) (49.5159637707,174.020846) (49.5173559728,172.699056) (49.5188672999,171.362242) (49.5204993412,170.010232)
(49.5221630565,168.71159) (49.5240351332,167.329446) (49.5259298368,166.001856) (49.5280482052,164.588899) (49.5301799088,163.231708)
(49.5325509701,161.787243) (49.5349258251,160.399782) (49.5374214095,158.997326) (49.540039234,157.579709) (49.5427808265,156.146761)
(49.5456477323,154.69831) (49.5486415145,153.234181) (49.5517637543,151.754191) (49.5550160518,150.258154) (49.5584000261,148.745873)
(49.5617299993,147.298016) (49.5648267387,145.998489) (49.5695415257,144.109443) (49.5745779922,142.195236) (49.5797083768,140.340217)
(49.5851565745,138.461123) (49.5909347082,136.557251) (49.5967695279,134.715972) (49.6029277741,132.850241) (49.6094212368,130.958636)
(49.6159283694,129.131245) (49.6224121707,127.369647) (49.6292003651,125.580198) (49.636686188,123.661989) (49.6506654126,120.197799)
(49.6832576877,112.317036) (49.6917826675,110.180901) (49.6990655355,108.284439) (49.707695786,105.913486) (49.7115798096,104.789885)
(49.7155328217,103.602574) (49.7195572959,102.342066) (49.7230658102,101.195076) (49.7266307897,99.9782912) (49.7296462783,98.9044978)
(49.7333205109,97.5353635) (49.7370579113,96.0674365) (49.7408613719,94.4876633) (49.7440837032,93.0750814) (49.7473562141,91.564849)
(49.7500118733,90.2791401) (49.7554281932,87.5640104) (49.7602864169,85.0618823) (49.7638270835,83.1937172) (49.7674284717,81.2511771)
(49.7710924614,79.2274803) (49.7748210782,77.1151769) (49.7848314198,71.3291253) (49.7978615571,63.7372731) (49.8073415596,58.1682025)
(49.8191279851,51.1871058) (49.8238363339,48.4347704) (49.8315771955,44.0339514) (49.8385629994,40.1983253) (49.8436759467,37.4744828)
(49.8488925271,34.7697303) (49.8542135911,32.0898367) (49.8596399004,29.4411836) (49.8651721164,26.8308264) (49.8696745149,24.775326)
(49.875398661,22.2540928) (49.8800550897,20.2814349) (49.8859721586,17.879579) (49.8919964935,15.5592362) (49.8981279211,13.3326869)
(49.9043660563,11.2134761) (49.9107102784,9.21654078) (49.9158614549,7.71804357) (49.9210793827,6.3175144) (49.9263633474,5.02490325)
(49.9317124935,3.85096719) (49.9371258122,2.80733574) (49.9426021285,1.90658146) (49.9453634945,1.51398879) (49.9481400866,1.16229661)
(49.9509310124,0.853375167) (49.9537270306,0.589076533) (49.9579247707,0.280202202) (49.9607252895,0.135371595) (49.9635270526,0.0416675345)
(49.9677312908,0) (50,0)
};}
% End of generated curves.
{\CSfont
\tikz[baseline=-.45ex]\draw[CSsim](0,0)--(5.5mm,0);\hspace{.28em}Simulation\hspace{1.12em}%
\tikz[baseline=-.45ex]\draw[CSref](0,0)--(5.5mm,0);\hspace{.28em}Envelope\hspace{1.12em}%
\tikz[baseline=-.45ex]{\draw[CSsg](0,0)--(5.5mm,0);
   \draw[CSrust,fill=white,line width=.69pt](2.75mm,0) circle[radius=.99pt];}%
\hspace{.28em}SG lower bound\par}
\vspace{1pt}
\begin{tikzpicture}
\begin{axis}[CSfreq,at={(0,30.3mm)},title={(a) Frequency (Hz), $r=0$}]
  \CSInitSimFreq{CSsim}
  \CSInitFreq{CSref}
  \CSminnote{\CSInitTime}{\CSInitNadir}
\end{axis}
\begin{axis}[CSmechanical,at={(43.9mm,30.3mm)},title={(b) SG response (MW), $r=0$}]
  \CSInitSimPower{CSsim}
  \CSInitPower{CSsg,mark=*,mark size=.99pt,mark options={solid,fill=white}}
\end{axis}
\begin{axis}[CSfreq,at={(0,0)},title={(c) Frequency (Hz), $r=\CSLastRound$},
             xlabel={Elapsed time (s)}]
  \CSLastSimFreq{CSsim}
  \CSLastFreq{CSref}
  \CSminnote{\CSLastTime}{\CSLastNadir}
\end{axis}
\begin{axis}[CSmechanical,at={(43.9mm,0)},title={(d) SG response (MW), $r=\CSLastRound$},
             xlabel={System frequency (Hz)}]
  \CSLastSimPower{CSsim}
  \CSLastPower{CSsg,mark=*,mark size=.99pt,mark options={solid,fill=white}}
\end{axis}
\end{tikzpicture}%
\endgroup
\AFTEfinishEnvelope

To further illustrate the adaptive updates, we consider
the loss of G1 in hour~22 as an example.
Fig.~\ref{fig:case_envelope} compares the frequency
trajectory envelopes and aggregate SG power responses
under the initial ($r=0$) and final ($r=5$) schedules.
After five adaptive updates, the frequency trajectory
envelope more closely follows the simulated frequency
trajectory, and the gap between the actual aggregate SG power response and its lower bound narrows substantially.
These results demonstrate the effectiveness of the
proposed method in reducing conservatism.

\subsection{Comparison of Scheduling Methods}
\label{sec:case_comparison}

To evaluate the effectiveness of the proposed AFTE
method, we compare it with two benchmark scheduling
methods.

\emph{i) Reserve UC} replaces the frequency constraints
in~\eqref{eq:uc_frequency} with the $N-1$ reserve
adequacy requirement
\begin{equation}
\Delta P_{ct}\le
\sum_{g\in\mathcal G_{ct}} R_{gt}
+\sum_{j\in\mathcal I_{ct}}(\overline w_{jt}-w_{jt}),
\quad \forall c,t.
\label{eq:case_reserve}
\end{equation}

\emph{ii) Linear SFR} employs a second-order linear SFR
model that neglects deadbands and response saturation~\cite{shiAnalyticalMethodAggregate2018}.
The nonlinear FN constraint is approximated using
a PWL function~\cite{ahmadiSecurityConstrainedUnitCommitment2014}. To prevent response saturation within
the prescribed frequency deviation and RoCoF limits,
SG reserves and RES power headroom must satisfy
\begin{equation}
\begin{aligned}
R_{gt}&\ge K_g\delta_{\mathrm N}u_{gt},\\
\overline w_{jt}-w_{jt}
&\ge K_{jt}\delta_{\mathrm N}+m_{jt}\rho.
\end{aligned}
\label{eq:case_linear_reserve}
\end{equation}

\subsubsection{Operating Cost Comparison}

Table~\ref{tab:case_cost} compares the operating
costs of the three scheduling methods.
As shown in Table~\ref{tab:case_cost}, the total operating
cost under AFTE is 8.82\% higher than that under Reserve UC
but 9.07\% lower than that under Linear SFR.
Reserve UC yields the lowest operating cost by considering
only reserve adequacy without accounting for frequency
dynamics. All available RES power is dispatched, leaving
no headroom for frequency support. To ensure frequency
security, AFTE commits additional SGs and partially
curtails RES generation to provide headroom for virtual
inertia and droop control.
Although neglecting deadbands and simplifying higher-order
SG dynamics may make the frequency security constraints
easier to satisfy, Linear SFR requires conservative
reserve allocation to ensure that the assumed linear
responses can be delivered without saturation.  Specifically, for given control
settings, both SGs and RESs must retain sufficient
headroom to accommodate their maximum response commands
according to~\eqref{eq:case_linear_reserve}.
These restrictive requirements result in excessive
SG reserve procurement, leading to higher overall
operating costs.

\begin{table}[!htbp]
\centering
\caption{Operating Costs of the Three Scheduling Methods}
\label{tab:case_cost}
\footnotesize
\setlength{\tabcolsep}{2pt}
\begin{tabular*}{\columnwidth}{@{\extracolsep{\fill}}lrrr@{}}
\toprule
Cost & Reserve UC & AFTE & Linear SFR \\
\midrule
Energy and no-load (\$) & 386\,580 & 449\,100 & 420\,541 \\
Startup and shutdown (\$) & 10\,150 & 11\,330 & 13\,130 \\
SG reserves (\$) & 60\,388 & 30\,458 & 112\,705 \\
Curtailment (\$) & 0 & 6543 & 656 \\
Total cost (\$) & 457\,118 & 497\,432 & 547\,031 \\
\bottomrule
\end{tabular*}
\end{table}

% fig4_frequency_metrics.tex. Compile directly for a cropped picture with no caption.
% Preamble for \input in the document body:
%   \usepackage{amsmath,pgfplots}
%   \pgfplotsset{compat=1.18}
% \input{Fig/fig4_frequency_metrics.tex} supplies the float, caption and label.
% Inside a figure* environment it inserts only the artwork.
\ifdefined\figure
  \ifcsname @captype\endcsname
    \let\AFTEfinishMetrics\relax
  \else
    \begin{figure*}[!t]
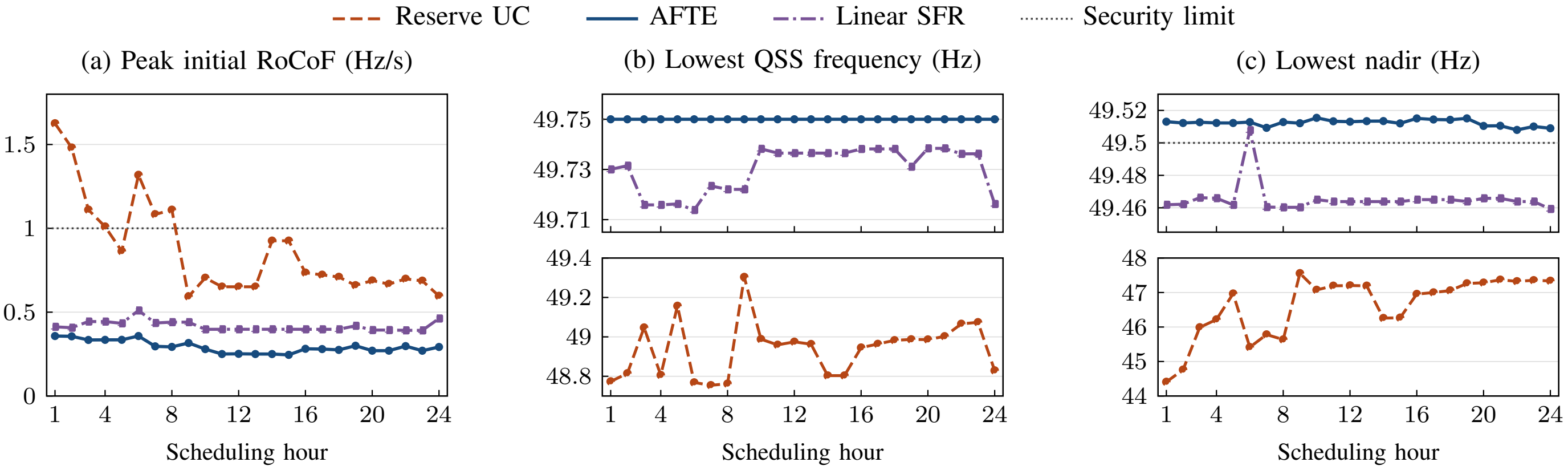

    \centering
    \def\AFTEfinishMetrics{%
    \caption{Worst-case frequency security metrics across all contingencies for the three scheduling methods.}
      \label{fig:case_metrics}
      \end{figure*}}
  \fi
\else
  \documentclass[10pt,border=2pt]{standalone}
  \usepackage{amsmath,pgfplots}
  \pgfplotsset{compat=1.18}
  \renewcommand{\rmdefault}{ptm}
  \def\AFTEfinishMetrics{\end{minipage}\end{document}}
  \begin{document}
  \begin{minipage}{43pc}
  \centering
\fi
\begingroup
\definecolor{CSnavy}{HTML}{174B7E}
\definecolor{CSrust}{HTML}{B64615}
\definecolor{CSviolet}{HTML}{785296}
\pgfplotsset{
  CSaxis/.style={width=44.6mm,height=29mm,scale only axis,
    axis lines=box,axis line style={line width=.48pt},
    tick pos=left,tick align=inside,major tick length=2pt,
    tick style={black,line width=.42pt},
    tick label style={font=\footnotesize},
    label style={font=\footnotesize},title style={font=\small,yshift=-1mm},
    ymajorgrids,grid style={black!13,line width=.32pt},
    scaled ticks=false,xticklabel style={/pgf/number format/fixed},
    yticklabel style={/pgf/number format/fixed,/pgf/number format/precision=2},
    every axis plot/.append style={line join=round}}
}
\tikzset{
  CSfirst/.style={CSrust,line width=.96pt,dash pattern=on 4pt off 1.8pt},
  CSlast/.style={CSnavy,line width=1.06pt},
  CSlinear/.style={CSviolet,line width=1.0pt,dash pattern=on 5pt off 1.5pt on 1pt off 1.5pt},
  CSlimit/.style={black!72,line width=.65pt,densely dotted}
}
\def\CSkey#1#2{\tikz[baseline=-.45ex]\draw[#1](0,0)--(6mm,0);\nobreak\hspace{.35em}#2}

% Curves from the saved schedules, generated by case_paper/illustrate.py.
\def\CSRAHourlyRate#1{\addplot[#1] coordinates {
(1,1.62557567) (2,1.48077122) (3,1.11057009) (4,1.00997078) (5,0.863611401)
(6,1.31797605) (7,1.08315952) (8,1.11003852) (9,0.593219207) (10,0.704412412)
(11,0.651437832) (12,0.651437832) (13,0.651437832) (14,0.925695281) (15,0.925695281)
(16,0.73490126) (17,0.722345168) (18,0.709845669) (19,0.659913065) (20,0.688211995)
(21,0.667497828) (22,0.698279268) (23,0.686827995) (24,0.596532496)
};}
\def\CSRAHourlyQSS#1{\addplot[#1] coordinates {
(1,48.7736396) (2,48.8147835) (3,49.0470028) (4,48.8059768) (5,49.1569951)
(6,48.7685429) (7,48.7543029) (8,48.7621756) (9,49.3034494) (10,48.9882824)
(11,48.9593745) (12,48.9747216) (13,48.9628986) (14,48.8033549) (15,48.8033549)
(16,48.9452592) (17,48.9637258) (18,48.9825077) (19,48.986914) (20,48.9862284)
(21,49.0026454) (22,49.0658061) (23,49.073915) (24,48.829176)
};}
\def\CSRAHourlyFN#1{\addplot[#1] coordinates {
(1,44.4081114) (2,44.7607426) (3,45.989551) (4,46.2170094) (5,46.966814)
(6,45.4148909) (7,45.7805127) (8,45.6355715) (9,47.5568589) (10,47.074417)
(11,47.1937889) (12,47.202801) (13,47.1944525) (14,46.2574903) (15,46.2681317)
(16,46.9544315) (17,46.9990433) (18,47.0567197) (19,47.2617305) (20,47.2826079)
(21,47.3685663) (22,47.3236826) (23,47.3531573) (24,47.3367216)
};}
\def\CSAFHourlyRate#1{\addplot[#1] coordinates {
(1,0.357684055) (2,0.355874833) (3,0.334341364) (4,0.33490417) (5,0.335079277)
(6,0.357733238) (7,0.296196599) (8,0.292903661) (9,0.316173008) (10,0.279715388)
(11,0.250322515) (12,0.251544107) (13,0.250299257) (14,0.250272275) (15,0.245361081)
(16,0.281543669) (17,0.279947725) (18,0.275052854) (19,0.29985976) (20,0.270258425)
(21,0.270340289) (22,0.297574731) (23,0.270062782) (24,0.292363805)
};}
\def\CSAFHourlyQSS#1{\addplot[#1] coordinates {
(1,49.75) (2,49.75) (3,49.75) (4,49.75) (5,49.75)
(6,49.75) (7,49.75) (8,49.75) (9,49.75) (10,49.75)
(11,49.75) (12,49.75) (13,49.75) (14,49.75) (15,49.75)
(16,49.75) (17,49.75) (18,49.75) (19,49.75) (20,49.75)
(21,49.75) (22,49.75) (23,49.75) (24,49.75)
};}
\def\CSAFHourlyFN#1{\addplot[#1] coordinates {
(1,49.5130584) (2,49.5122521) (3,49.5127168) (4,49.5122889) (5,49.5122546)
(6,49.5128218) (7,49.5092745) (8,49.512834) (9,49.51213) (10,49.515438)
(11,49.5133162) (12,49.5130354) (13,49.5133912) (14,49.5134411) (15,49.5120217)
(16,49.5150849) (17,49.5144105) (18,49.514221) (19,49.5151104) (20,49.5104424)
(21,49.5105488) (22,49.5079907) (23,49.5101004) (24,49.5089991)
};}
\def\CSLinHourlyRate#1{\addplot[#1] coordinates {
(1,0.412621602) (2,0.40727981) (3,0.444064529) (4,0.4437789) (5,0.433309596)
(6,0.510101497) (7,0.435476257) (8,0.440392421) (9,0.440392421) (10,0.397577541)
(11,0.397908585) (12,0.398001765) (13,0.397908585) (14,0.398001765) (15,0.398001765)
(16,0.39778409) (17,0.397680815) (18,0.397680815) (19,0.41882741) (20,0.393281249)
(21,0.393281249) (22,0.39159514) (23,0.391342285) (24,0.462184171)
};}
\def\CSLinHourlyQSS#1{\addplot[#1] coordinates {
(1,49.7300119) (2,49.7315054) (3,49.7158785) (4,49.7158672) (5,49.7162505)
(6,49.7138229) (7,49.7234288) (8,49.7220512) (9,49.7220589) (10,49.7382106)
(11,49.7365228) (12,49.7364999) (13,49.7365228) (14,49.7364999) (15,49.7364999)
(16,49.7381598) (17,49.7381852) (18,49.7381852) (19,49.7310841) (20,49.7384027)
(21,49.7384027) (22,49.7362001) (23,49.7362601) (24,49.7162261)
};}
\def\CSLinHourlyFN#1{\addplot[#1] coordinates {
(1,49.4618761) (2,49.4622068) (3,49.4662195) (4,49.4659333) (5,49.4618181)
(6,49.5078032) (7,49.4604541) (8,49.4602904) (9,49.4603082) (10,49.4650291)
(11,49.4638296) (12,49.4638359) (13,49.4638296) (14,49.4638359) (15,49.4638359)
(16,49.4650421) (17,49.4650356) (18,49.4650356) (19,49.4639124) (20,49.465854)
(21,49.465854) (22,49.4638699) (23,49.4638532) (24,49.4592899)
};}
% End of generated curves.
{\small
\CSkey{CSfirst}{Reserve UC}\qquad
\CSkey{CSlast}{AFTE}\qquad
\CSkey{CSlinear}{Linear SFR}\qquad
\CSkey{CSlimit}{Security limit}\par}
\smallskip
\pgfplotsset{
  CShour/.style={CSaxis,width=46.5mm,height=16mm,xmin=.5,xmax=24.5,
    xtick={1,4,8,12,16,20,24},xlabel={Scheduling hour}},
  CSupper/.style={CShour,at={(0,19mm)},anchor=south west,
    xticklabels=\empty,xlabel={}},
  CSlower/.style={CShour,at={(0,0)},anchor=south west}}
\begin{tikzpicture}
\begin{axis}[CSlower,height=35mm,title={(a) Peak initial RoCoF (Hz/s)},
  ymin=0,ymax=1.8,ytick={0,.5,1,1.5}]
\addplot[CSlimit] coordinates {(.5,1)(24.5,1)};
\CSRAHourlyRate{CSfirst,mark=*,mark size=.94pt}
\CSAFHourlyRate{CSlast,mark=*,mark size=.82pt}
\CSLinHourlyRate{CSlinear,mark=square*,mark size=.85pt}
\end{axis}
\end{tikzpicture}\hfill
\begin{tikzpicture}
\begin{axis}[CSupper,title={(b) Lowest QSS frequency (Hz)},
  ymin=49.705,ymax=49.76,ytick={49.71,49.73,49.75}]
\addplot[CSlimit] coordinates {(.5,49.75)(24.5,49.75)};
\CSAFHourlyQSS{CSlast,mark=*,mark size=.82pt}
\CSLinHourlyQSS{CSlinear,mark=square*,mark size=.85pt}
\end{axis}
\begin{axis}[CSlower,ymin=48.7,ymax=49.4,ytick={48.8,49,49.2,49.4}]
\CSRAHourlyQSS{CSfirst,mark=*,mark size=.94pt}
\end{axis}
\end{tikzpicture}\hfill
\begin{tikzpicture}
\begin{axis}[CSupper,title={(c) Lowest nadir (Hz)},
  ymin=49.445,ymax=49.53,ytick={49.46,49.48,49.50,49.52}]
\addplot[CSlimit] coordinates {(.5,49.5)(24.5,49.5)};
\CSAFHourlyFN{CSlast,mark=*,mark size=.82pt}
\CSLinHourlyFN{CSlinear,mark=square*,mark size=.85pt}
\end{axis}
\begin{axis}[CSlower,ymin=44,ymax=48,ytick={44,45,...,48}]
\CSRAHourlyFN{CSfirst,mark=*,mark size=.94pt}
\end{axis}
\end{tikzpicture}%
\endgroup
\AFTEfinishMetrics

\subsubsection{Frequency Security Comparison}

To evaluate the frequency security of the three
schedules, time-domain simulations are conducted for
all contingencies
using the nonlinear SFR model in
Section~\ref{sec:frequency_dynamics}.
Fig.~\ref{fig:case_metrics} presents the worst-case
values of the three frequency security metrics across
all contingencies in each scheduling interval.
Only the proposed AFTE method satisfies all three
security limits throughout the scheduling horizon,
with a maximum initial RoCoF magnitude of 0.3577~Hz/s,
a minimum QSS frequency of 49.75~Hz, and a minimum
FN of 49.508~Hz.

Despite satisfying the $N-1$ reserve adequacy
requirement, Reserve UC violates the initial RoCoF
limit in seven hours and both the QSS frequency and
FN limits in all 24 hours. The minimum FN drops to
44.4081~Hz in the absence of underfrequency load
shedding. These results demonstrate that sufficient
reserve capacity alone cannot guarantee frequency
security without accounting for the dynamic response
characteristics of individual resources.
Linear SFR satisfies the initial RoCoF limit in all
24 hours but violates the QSS frequency and FN limits
in 24 and 23 hours, respectively. The minimum QSS
frequency and FN reach 49.7138 and 49.4593~Hz,
respectively. These violations are primarily attributable to the
neglect of deadbands and the simplification of higher-order
SG dynamics, which lead to an overestimation of
the available frequency support.

\subsection{Sensitivity Analysis}
\label{sec:case_sensitivity}

\subsubsection{Number of Envelope Segments}

To investigate the impact of the number of envelope
segments, the base-case value of $N=18$ is reduced
to 10 and increased to 26, with both deadband
thresholds retained as partition nodes in each case.

\begin{table}[!htbp]
\centering
\caption{Impact of the Number of Envelope Segments}
\label{tab:case_grid}
\footnotesize
\setlength{\tabcolsep}{2pt}
\begin{tabular*}{\columnwidth}{@{\extracolsep{\fill}}cccc@{}}
\toprule
$N$ & Total cost (\$) & Solver time (s) & Min. FN (Hz) \\
\midrule
10 & 498\,019 & 60.6  & 49.5179 \\
18 & 497\,432 & 196.3 & 49.5080 \\
26 & 497\,218 & 400.9 & 49.5050 \\
\bottomrule
\end{tabular*}
\end{table}

As shown in Table~\ref{tab:case_grid}, increasing $N$
reduces the conservatism of the AFTE at the expense
of computational efficiency.
Specifically, increasing $N$ from 10 to 18 reduces
the total operating cost by \$587, whereas a further
increase to 26 yields only \$214 in additional savings
while more than doubling the cumulative solver time.
Moreover, the minimum FN gradually approaches the
security limit of 49.50~Hz without violating it.
These results demonstrate that frequency security
is preserved even with a relatively coarse partition,
while finer partitions yield diminishing economic
benefits.

% fig6_res_growth.tex  |  PGFPlots 1.18, all data included.
% Compile this file directly for a cropped figure.
% To insert the numbered figure in a paper, put these in the preamble:
%   \usepackage{pgfplots}
%   \pgfplotsset{compat=1.18}
% Then use \input{Fig/fig6_res_growth.tex} in the document body.
% Inside an existing figure environment, only the picture is inserted.
\ifdefined\figure
  \ifcsname @captype\endcsname
    \let\AFTEgrowthFinish\relax
  \else
    \begin{figure}[!t]
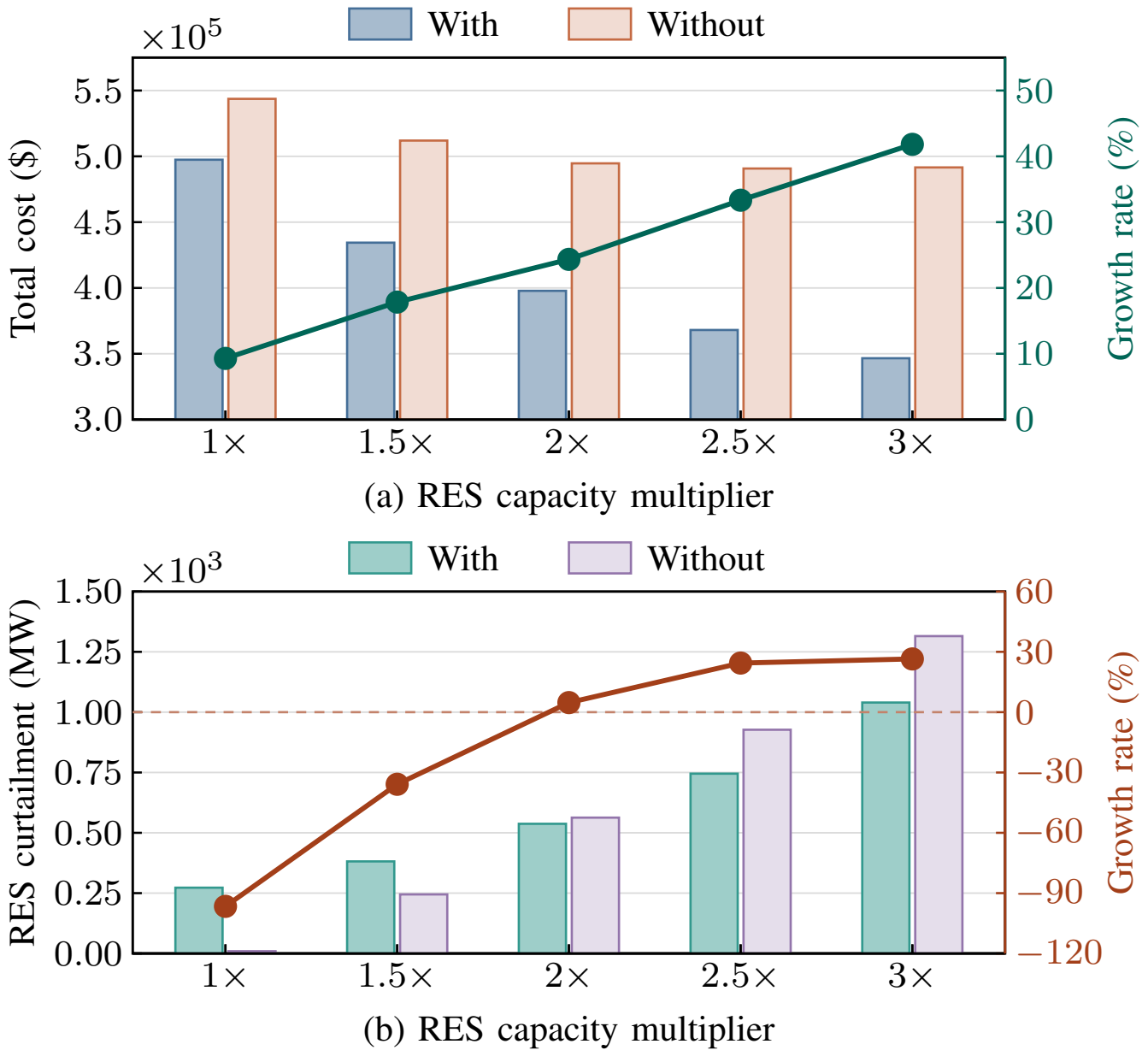

    \centering
    \def\AFTEgrowthFinish{%
    \caption{Impact of RES frequency support on (a) total operating
    cost and (b) average RES curtailment at different RES capacity
    levels.}
      \label{fig:res_multiplier}
      \end{figure}}
  \fi
\else
  \documentclass[10pt,border=2pt]{standalone}
  \usepackage{pgfplots}
  \renewcommand{\rmdefault}{ptm}
  \pgfplotsset{compat=1.18}
  \def\AFTEgrowthFinish{\end{document}}
  \begin{document}
\fi
\begingroup
% Change these three dimensions here or define them before \input.
% The gap is measured between the two axis frames, including the labels.
\providecommand{\AFTEPlotWidth}{67.5mm}
\providecommand{\AFTEPlotHeight}{28mm}
\providecommand{\AFTEPlotGap}{13.3mm}
\pgfmathsetlengthmacro{\AFTEPlotPitch}{\AFTEPlotHeight+\AFTEPlotGap}
\pgfmathsetlengthmacro{\AFTEHalfHeight}{0.5*\AFTEPlotHeight}
\pgfmathsetlengthmacro{\AFTEHalfWidth}{0.5*\AFTEPlotWidth}
\pgfmathsetlengthmacro{\AFTERightTitle}{\AFTEPlotWidth+9.15mm}

% Paired AFTE runs in case_paper/results/res_pairs/scenarios.csv.
% Growth = 100 * (Without / With - 1), using unrounded data.
\definecolor{CSnavy}{HTML}{174B7E}
\definecolor{CSrust}{HTML}{B64615}
\definecolor{CSteal}{HTML}{007F72}
\definecolor{CSviolet}{HTML}{785296}
\definecolor{CScostRate}{HTML}{006657}
\definecolor{CScurtRate}{HTML}{A33F19}
\begin{tikzpicture}
\tikzset{
  CSwith/.style={draw=CSwithInk!80,fill=CSwithInk!38,line width=.5pt},
  CSwithout/.style={draw=CSwithoutInk!80,fill=CSwithoutInk!19,line width=.5pt},
  CSgrowth/.style={color=CSrate,solid,line width=1.1pt,
    line join=round,line cap=round,mark=*,mark size=2pt,
    mark options={solid,fill=CSrate,draw=none}}}
\def\CSpanelLabels#1{%
  \node[font=\footnotesize,rotate=90,inner sep=0pt]
    at (-8.35mm,\AFTEHalfHeight) {#1};
  \node[font=\footnotesize,rotate=90,text=CSrate,inner sep=0pt]
    at (\AFTERightTitle,\AFTEHalfHeight) {Growth rate (\%)};
  \begin{scope}[shift={(\AFTEHalfWidth,\AFTEPlotHeight)}]
    \draw[CSwith] (-17mm,1.4mm) rectangle (-12.2mm,3.8mm);
    \node[font=\footnotesize,anchor=west,inner sep=0pt] at (-11mm,2.6mm) {With};
    \draw[CSwithout] (0mm,1.4mm) rectangle (4.8mm,3.8mm);
    \node[font=\footnotesize,anchor=west,inner sep=0pt] at (6mm,2.6mm) {Without};
  \end{scope}}
\pgfplotsset{
  CSpair/.style={width=\AFTEPlotWidth,height=\AFTEPlotHeight,scale only axis,
    tick align=inside,major tick length=2pt,
    label style={font=\footnotesize},scaled ticks=false,
    ymajorgrids,xticklabel style={/pgf/number format/fixed},
    yticklabel style={/pgf/number format/fixed,/pgf/number format/precision=2},
    at={(0,0)},anchor=south west,xmin=.73,xmax=3.27,
    xtick={1,1.5,2,2.5,3},
    xticklabels={$1\times$,$1.5\times$,$2\times$,$2.5\times$,$3\times$},
    ticklabel style={font=\footnotesize,inner sep=2pt}},
  CSbars/.style={CSpair,axis lines=box,xtick pos=bottom,ytick pos=left,
    axis line style={black,line width=.55pt},tick style={black,line width=.48pt},
    grid style={black!14,line width=.35pt},
    tick scale binop=\times,
    every y tick scale label/.style={at={(axis description cs:0,1)},
      anchor=south west,inner sep=1pt,font=\footnotesize}},
  % Redraw the bottom axis and ticks above the bars, leaving the grid behind.
  CSright/.style={CSpair,axis x line*=bottom,axis y line*=right,
    axis line style={CSrate,line width=.55pt},
    tick style={CSrate,line width=.48pt},yticklabel style={text=CSrate},
    x axis line style={black},x tick style={black},
    ytick pos=right,xtick pos=bottom,xticklabel=\empty,ymajorgrids=false,
    axis background/.style={fill=none}},
  CSleftbar/.style={ybar,bar width=3.65mm,bar shift=-2.05mm,CSwith},
  CSrightbar/.style={ybar,bar width=3.65mm,bar shift=2.05mm,CSwithout}}
\begin{scope}[yshift=\AFTEPlotPitch]
\colorlet{CSwithInk}{CSnavy}
\colorlet{CSwithoutInk}{CSrust}
\colorlet{CSrate}{CScostRate}
\CSpanelLabels{Total cost (\$)}
\begin{axis}[CSbars,xlabel={\footnotesize (a) RES capacity multiplier},
  ymin=300000,ymax=575000,
  ytick={300000,350000,...,550000},scaled y ticks=base 10:-5,
  yticklabel style={/pgf/number format/fixed,/pgf/number format/fixed zerofill,
                    /pgf/number format/precision=1}]
\addplot[CSleftbar] coordinates {
  (1,497431.72) (1.5,434413.18) (2,397826.45) (2.5,368067.00) (3,346609.67)};
\addplot[CSrightbar] coordinates {
  (1,543670.93) (1.5,511972.08) (2,494669.02) (2.5,490741.34) (3,491568.51)};
\end{axis}
\begin{axis}[CSright,ymin=0,ymax=55,ytick={0,10,...,50}]
\addplot[CSgrowth] coordinates {
  (1,9.2956) (1.5,17.8537) (2,24.3429) (2.5,33.3293) (3,41.8219)};
\end{axis}
\end{scope}
\begin{scope}
\colorlet{CSwithInk}{CSteal}
\colorlet{CSwithoutInk}{CSviolet}
\colorlet{CSrate}{CScurtRate}
\CSpanelLabels{RES curtailment (MW)}
\begin{axis}[CSbars,xlabel={\footnotesize (b) RES capacity multiplier},
  ymin=0,ymax=1500,
  ytick={0,250,...,1500},scaled y ticks=base 10:-3,
  yticklabel style={/pgf/number format/fixed,/pgf/number format/fixed zerofill,
                    /pgf/number format/precision=2}]
\addplot[CSleftbar] coordinates {
  (1,272.6192) (1.5,381.5361) (2,537.3574) (2.5,745.1797) (3,1039.9064)};
\addplot[CSrightbar] coordinates {
  (1,9.3391) (1.5,244.7121) (2,562.9021) (2.5,927.1522) (3,1315.1448)};
\end{axis}
\begin{axis}[CSright,ymin=-120,ymax=60,ytick={-120,-90,...,60}]
\draw[CSrate!65,line width=.5pt,dash pattern=on 2.2pt off 1.8pt]
  (axis cs:.73,0)--(axis cs:3.27,0);
\addplot[CSgrowth] coordinates {
  (1,-96.5743) (1.5,-35.8613) (2,4.7538) (2.5,24.4199) (3,26.4676)};
\end{axis}
\end{scope}
\end{tikzpicture}
\endgroup
\AFTEgrowthFinish

\subsubsection{Impact of RES Installed Capacity}
\label{sec:res_participation}

To investigate the value of RES frequency support
under different RES penetration levels, the installed
capacity and hourly available power of each RES plant
are scaled by a common multiplier
$\kappa\in\{1,1.5,2,2.5,3\}$, corresponding to a total
RES capacity ranging from 1.5 to 4.5~GW.
For each capacity level, the proposed AFTE method
is applied with and without RES frequency support.
In the latter case, both $H_{jt}^{\mathrm V}$ and
$K_{jt}$ are fixed at zero.
The growth rates in Fig.~\ref{fig:res_multiplier}
represent the percentage changes resulting from
disabling RES frequency support, relative to the
case with RES frequency support.

As shown in Fig.~\ref{fig:res_multiplier}(a), RES
participation reduces the total operating cost at
all capacity levels, with increasingly pronounced
economic benefits as RES capacity increases.
Specifically, disabling RES frequency support
increases the total operating cost by 9.30\% at
$\kappa=1$ and 41.82\% at $\kappa=3$.
Without RES frequency support, the operating cost
remains nearly unchanged beyond $\kappa=2$, as
the reliance on SGs for frequency support limits
the economic benefits of additional RES capacity.

Interestingly, Fig.~\ref{fig:res_multiplier}(b) shows
that the impact of RES participation on curtailment
reverses as RES capacity increases.
At $\kappa=1$, disabling RES frequency support reduces
the average curtailed power by 96.57\%, since RES
plants no longer need to retain power headroom for
frequency control.
However, this reduction diminishes with increasing
RES capacity and reverses at $\kappa=2$.
At $\kappa=3$, disabling RES frequency support
increases curtailment by 26.47\%.
This phenomenon can be attributed to the increasing
reliance on SG commitment for frequency security.
As RES penetration increases, decommitting SGs to
accommodate more RES generation reduces synchronous
inertia and PFR capability, thereby deteriorating
post-contingency frequency dynamics.
Without RES frequency support, additional SGs must
remain online to maintain frequency security.
However, their minimum generation requirements
necessitate further RES curtailment.
By providing virtual inertia and PFR, RESs reduce
the need for SG commitment. 

\section{Conclusion}
\label{sec:conclusion}
This paper proposes an AFTE method for scheduling
low-inertia power systems with $N-1$ frequency security
guarantees. Frequency security constraints are derived
directly from a high-order nonlinear SFR model that
captures heterogeneous unit dynamics, deadbands, and
saturation. By exploiting positive invariance, we prove
that, for fixed reference trajectories, a finite set
of linear constraints guarantees continuous-time FN
security. An alternating optimization algorithm further
reduces conservatism through adaptive reference
trajectory updates.
Numerical results on a modified IEEE 39-bus system
demonstrate that the proposed method reduces operating
costs by 9.07\% compared with Linear SFR while satisfying
all frequency security limits under the simulated
contingencies. Moreover, the economic benefits of RES
frequency support become increasingly pronounced as
RES penetration increases.

\bibliographystyle{IEEEtran}
\bibliography{references}

\end{document}